\RequirePackage{fix-cm}
\documentclass[twocolumn]{svjour3}
\smartqed
\usepackage{tablefootnote} 
\usepackage{amsmath,amssymb,amsfonts}
\usepackage{graphicx}
\usepackage{booktabs}
\usepackage{array}
\usepackage{xcolor}
\usepackage{hyperref}
\hypersetup{colorlinks=true,linkcolor=blue!70!black,citecolor=blue!70!black,urlcolor=blue!70!black}

\newcommand{\Msun}{M_{\odot}}
\newcommand{\kFDM}{k_{F}^{\mathrm{DM}}}
\newcommand{\kFmax}{k_{F,\max}^{\mathrm{DM}}}
\newcommand{\Mturn}{M_{\mathrm{turn}}}
\newcommand{\Rturn}{R_{\mathrm{turn}}}
\newcommand{\Cturn}{C_{\mathrm{turn}}}
\newcommand{\Cmax}{C_{\max}}
\newcommand{\Mmax}{M_{\max}}
\newcommand{\dRlow}{\Delta R_{\mathrm{low}}}
\newcommand{\dRhigh}{\Delta R_{\mathrm{high}}}

\journalname{Eur. Phys. J. C}
\begin{document}

\title{Can Higgs-portal fermionic dark matter mimic the quark-matter signatures in the neutron-star mass--radius curve?}
\titlerunning{Can Higgs-portal fermionic dark matter mimic the quark-matter signatures in the neutron-star mass--radius curve?}

\author{Monmoy Molla \and Shahil Akhtar \and Mehedi Kalam}
\authorrunning{M.~Molla et al.}

\institute{Monmoy Molla \at
Department of Physics, Aliah University, New Town, Kolkata 700160, West Bengal, India\\
\email{monmoy.phys.rs@aliah.ac.in}
\and
Shahil Akhtar \at
Department of Physics, Aliah University, New Town, Kolkata 700160, West Bengal, India\\
\email{info2shahil@gmail.com}
\and
Mehedi Kalam \at
Department of Physics, Aliah University, New Town, Kolkata 700160, West Bengal, India\\
\email{mehedikalam.phys@aliah.ac.in}}

\date{Received: date / Accepted: date}
\maketitle

\begin{abstract}
Recent Bayesian analyses of neutron-star (NS) mass--radius curves identify two geometric criteria favoring deconfined quark matter in NS cores: a local radius maximum ($dR/dM=0$) at a mass $M_{\rm turn}>1.7\,M_\odot$, and a radius contrast $X=[R(2.0)-R(1.6)]-[R(1.6)-R(1.4)]>-0.2$ km. Since dark matter (DM) captured in NSs also alters their structure, we ask whether a dark core could mimic this signature. We construct 15,000 DM-admixed equations of state (EoSs) using three density-dependent relativistic mean-field (DDRMF) models (DDB, DDBy, GDFM) coupled to Higgs-portal fermionic DM ($m_\chi=200$ GeV, $y_{\rm DM}=0.01$), with 5,000 DM Fermi momenta $k_F^{\rm DM}\in[0,0.06]$ GeV per model. DM softens the EoS monotonically, and $2.0\,M_\odot$ stars survive only up to $k_F^{\rm max}=0.0325$, 0.0146, and 0.0419 GeV for DDB, DDBy, and GDFM, respectively (7,418 EoSs, 49.45$\%$). For these, $X$ spans $[-0.511,-0.364]$, $[-0.931,-0.769]$, and $[-0.393,-0.240]$ km (medians $-0.383$, $-0.782$, $-0.256$ km), respectively. Increasing $k_F^{\rm DM}$ drives $X$ further from the quark-matter threshold, following a near-universal relation $X(k_F^{\rm DM})-X(0)\simeq-0.139\,u^{3.87}$ km, where $u=k_F^{\rm DM}/k_F^{\rm max}$ (root-mean-squared error (RMSE) $=0.0056$ km). No DM-admixed configuration yields $X>-0.2$ km (0/7,418) or $M_{\rm turn}>1.7\,M_\odot$ (0/15,000; all lie in 1.05--1.57 $M_\odot$). Hence these criteria are robust against contamination by Higgs-portal fermionic DM within the explored model space. Combining $X$ with the compactness $C_{1.4}$ helps to break the degeneracy between DM-admixed and hyperonic stars. Hyperon onset favors a larger $R_{1.4}$ (smaller $C_{1.4}$), whereas DM raises $C_{1.4}$ while making $X$ more negative.
\end{abstract}

\section{Introduction}
\label{sec:intro}

Neutron stars (NSs) represent the densest long-lived baryonic systems in the observable Universe, compressing matter in their cores to densities several times the nuclear saturation density $\rho_0 \simeq 0.15$--$0.16\;\mathrm{fm}^{-3}$ at temperatures far below the Fermi scale~\cite{Glendenning1997,Lattimer2001}. As such, NSs serve as unique astrophysical laboratories for probing the high-density, low-temperature regime of the quantum chromodynamics (QCD) phase diagram---a region inaccessible to terrestrial heavy-ion colliders and presently intractable to first-principles lattice QCD calculations due to the fermion sign problem.
Over the past decade, multi-messenger astrophysics has transformed our empirical grasp of the dense-matter equation of state (EoS). Precision radio timing of heavy millisecond pulsars has established a lower bound on the maximum gravitational mass of NSs above two solar masses, notably via PSR~J0348+0432 ($M = 2.01 \pm 0.04\,\Msun$)~\cite{Antoniadis2013} and PSR~J0740+6620 ($M = 2.08 \pm 0.07\,\Msun$)~\cite{Fonseca2021}. Simultaneously, pulse-profile modeling by the Neutron Star Interior Composition Explorer (NICER) has delivered simultaneous mass and radius constraints for PSR~J0030+0451~\cite{Riley2019}, PSR~J0740+6620~\cite{Riley2021}, the nearby bright pulsar PSR~J0437$-$4715~\cite{Choudhury2024}, and the canonical-mass edge-on pulsar PSR~J0614$-$3329~\cite{Mauviard2025}. Complementing electromagnetic observations, the binary NS merger GW170817 detected by the LIGO--Virgo collaboration placed an upper bound on the dimensionless tidal deformability of a $1.4\,\Msun$ star, $\Lambda_{1.4} \le 580$ at the $90\%$ credible level~\cite{Abbott2018}. Looking ahead, next-generation X-ray and gravitational-wave facilities---including the enhanced X-ray Timing and Polarimetry mission (eXTP)~\cite{Zhang2019eXTP}, NewAthena~\cite{Cruise2025NewAthena}, the Square Kilometre Array (SKA)~\cite{Watts2015}, the Einstein Telescope (ET)~\cite{Maggiore2020ET}, and Cosmic Explorer (CE)~\cite{Reitze2019CE}---are projected to shrink mass and radius uncertainties to the $\sim 1\%$ level, opening the prospect of directly reading the microscopic composition of NS cores from macroscopic observables.

Despite these observational breakthroughs, extracting the internal composition of a NS from its macroscopic structure remains a subtle inverse problem. Even within purely nucleonic $\beta$-equilibrated matter, recovering the proton fraction and high-density nuclear symmetry energy from the pressure--energy-density relation $P(\varepsilon)$ suffers from a well-documented degeneracy between the isoscalar and isovector nuclear interaction channels~\cite{Mondal2022,Imam2022,deTovar2021}. Model-agnostic EoS reconstructions---bridging low-density chiral effective field theory ($\chi$EFT)~\cite{Hebeler2013,Drischler2019} and high-density perturbative QCD (pQCD)~\cite{Komoltsev2022} via piecewise polytropes, speed-of-sound parametrizations, or Gaussian processes~\cite{Tews2018,Annala2020,Altiparmak2022,Annala2023,Ecker2025}---have tightly delineated the viable $(P,\varepsilon)$ band and identified non-monotonic sound-speed structures consistent with quark cores, yet they cannot by themselves uniquely identify the active microscopic degrees of freedom. Identifying exotic components such as hyperons, $\Delta$-isobars, deconfined quarks, or trapped dark matter (DM) therefore requires observables sensitive to the \emph{shape}---specifically the slope, turning points, and discrete curvature---of the $M(R)$ and $\Lambda(M)$ relations~\cite{Han2020,Ferreira2024,Ferreira2025,Bauswein2026,Albino2026}.

A decisive advance along this line was recently achieved by Malik \emph{et al.}~\cite{Malik2026quark}, who analyzed more than $250{,}000$ Bayesian-inferred EoSs spanning five nucleonic relativistic mean-field (RMF) families~\cite{Cartaxo2026}, five hyperonic RMF families~\cite{Sanson2026}, and four hybrid quark--hadron constructions (NJL variants and MFTQCD), all conditioned on nuclear saturation properties, $\chi$EFT, pQCD thermodynamic consistency, NICER radii, and GW170817. Building on earlier work demonstrating that a strictly negative mass--radius slope ($dR/dM < 0$) above $1\,\Msun$ strongly favors purely nucleonic matter~\cite{Ferreira2024}, Malik \emph{et al.} examined stars exhibiting a positive-slope segment and a consequent interior radius maximum ($dR/dM = 0$) at mass $\Mturn > 1\,\Msun$. They discovered two sharp phenomenological criteria signaling the presence of deconfined quark matter:

\begin{enumerate}
    \item A turning-point mass occurring above $\Mturn > 1.7\,\Msun$, a high-mass domain populated almost exclusively by hybrid stars (class median $1.691\,\Msun$), in contrast to hyperonic stars (peaking narrowly near $1.521\,\Msun$) and nucleonic stars (peaking below $1.3\,\Msun$, median $1.258\,\Msun$).
    \item A discrete second-difference radius contrast anchored at $1.6\,\Msun$,
    \begin{equation}
    \begin{aligned}
      X &\equiv [R(2.0) - R(1.6)] - [R(1.6) - R(1.4)] \\
        &= \dRhigh - \dRlow ,
    \end{aligned}
    \label{eq:X_intro}
    \end{equation}
    where $R(a)$ denotes the radius (in km) of a gravitational mass $a\,\Msun$ star along the same EoS sequence. Hybrid stars shift systematically toward larger (less negative) $X$, with $\simeq 41\%$ of sampled hybrid EoSs satisfying $X > -0.2\;\mathrm{km}$ (median $-0.240\;\mathrm{km}$), whereas nucleonic and hyperonic ensembles remain confined to more negative values.
\end{enumerate}
Remarkably, when tested against the six nonparametric ``golden'' EoSs A--F of Ecker \emph{et al.}~\cite{Ecker2025}---selected to span the central $68\%$ credible region of $\chi$EFT, pQCD, and astrophysically conditioned dense-matter ensembles---five of the six (B--F) simultaneously exhibit $\Mturn \gtrsim 1.7\,\Msun$ and $X > -0.2\;\mathrm{km}$, and the criterion was independently corroborated on curated CompOSE tables~\cite{CompOSE2022}. In addition, Malik \emph{et al.} showed that the compactness of the maximum-mass configuration, $\Cmax = G\Mmax/[R(\Mmax)c^2]$, separates nucleonic stars ($\Cmax \in [0.26, 0.30]$, median $0.2814$) from hyperonic stars ($\Cmax \in [0.24, 0.27]$, median $0.2547$), while $1.4\,\Msun$ hyperonic stars exhibit systematically \emph{smaller} canonical compactness $C_{1.4}$ (larger $R_{1.4}$) than nucleonic stars because a stiffer low-density EoS is required to compensate for hyperon softening and still sustain $2\,\Msun$.

Parallel to the search for deconfined quarks, a distinct frontier of compact-star astrophysics asks whether NSs harbor an admixture of DM~\cite{Rubin1978,Bauer2019}. Because of their immense gravitational potential and ultrahigh baryon density, NSs traversing the Galactic DM halo can scatter and gravitationally capture DM particles over astrophysical timescales~\cite{Goldman1989,Bertone2008,Kouvaris2010}, with capture rates potentially enhanced in binary systems~\cite{Brayeur2012} or augmented by dark-sector production mechanisms~\cite{Ellis2018a}. Numerous microscopic realizations---bosonic and fermionic, asymmetric or self-interacting, treated within single-fluid or two-fluid general-relativistic frameworks---have been explored~\cite{Panotopoulos2017,Das2019,Tolos2015,Dengler2022,Barbat2024,Giangrandi2023,Ivanytskyi2020,Rutherford2023,Thakur2025,Molla2025influence,Xiang2014}. Among these, the Higgs-portal fermionic DM scenario, in which a heavy neutralino-like Dirac fermion $\chi$ ($m_\chi \sim 200\;\mathrm{GeV}$) interacts with nucleons via Standard-Model Higgs exchange~\cite{Panotopoulos2017,Das2019,Murakami2001,Arcadi2020}, offers a minimal, gauge-invariant benchmark that naturally evades both invisible Higgs decay limits ($m_\chi > m_h/2$) and current direct-detection bounds from XENONnT~\cite{Aprile2023} and LUX-ZEPLIN (LZ)~\cite{Aalbers2023}.

In our recent companion investigation~\cite{Molla2026imprints}, we systematically studied Higgs-portal fermionic DM admixed into three density-dependent relativistic mean-field (DDRMF) functionals (DDME \cite{Typel1999}, DDB \cite{Malik2022DDB}, and GDFM \cite{Gogelein2008,Char2023}) across DM Fermi momenta $\kFDM = 0.02$--$0.06\;\mathrm{GeV}$ and confronted the DM-induced shifts in $\Mmax$, $R_{1.4}$, $\Lambda_{1.4}$, $dR/dM$, and the central sound speed $c_s^2$ against the Bayesian nucleonic posterior of Cartaxo \emph{et al.}~\cite{Cartaxo2026}. That study established that captured fermionic DM acts as a heavy, nearly pressureless energy-density component that monotonically softens the global EoS, lowering $\Mmax$, $R_{1.4}$, and $\Lambda_{1.4}$ along near-universal scaling trajectories while driving $\Lambda_{1.4}$ up to $\simeq 8\sigma$ below the nucleonic posterior band at $\kFDM = 0.06\;\mathrm{GeV}$. Crucially, however, Ref.~\cite{Molla2026imprints} emphasized that a reduction of $\Lambda_{1.4}$ or $\Mmax$ alone signals generic high-density softening rather than uniquely identifying its microscopic origin, leaving open how DM behaves under the newly proposed mass--radius curvature diagnostics of Ref.~\cite{Malik2026quark}.

This convergence of developments raises an urgent, concrete question: \emph{If a NS core possesses Higgs-portal fermionic DM, what values and ranges of $X$, $\Mturn$, and $\Cmax$ are realized---and could a DM core generate false positives in the $X > -0.2\;\mathrm{km}$ and $\Mturn > 1.7\,\Msun$ quark-matter criteria?} Answering this question is essential for safeguarding claims of quark-matter detection in future precision $M$--$R$ measurements.

In the present work, we perform a comprehensive high-resolution study of $X$, $\Mturn$, $\Cmax$, and $C_{1.4}$ across three representative DDRMF nuclear functionals---DDB~\cite{Malik2022DDB}, DDBy~\cite{Malik2022DDBy}, and GDFM~\cite{Gogelein2008,Char2023}---spanning distinct isoscalar and isovector high-density extrapolations. Following the coupled Higgs-portal formalism of Ref.~\cite{Molla2026imprints}, we generate $5{,}000$ uniformly spaced DM-admixed EoSs over $\kFDM \in [0, 0.06]\;\mathrm{GeV}$ for each functional ($15{,}000$ EoSs in total) and solve the Tolman--Oppenheimer--Volkoff (TOV) equations to extract all geometric mass--radius diagnostics. Our central findings are threefold: (i) DM-admixed NSs never mimic quark matter, yielding $0\%$ false positives for both $X > -0.2\;\mathrm{km}$ ($0/7{,}418$) and $\Mturn > 1.7\,\Msun$ ($0/15{,}000$); (ii) DM shifts $X$ strictly downward across all functionals, populating $X \in [-0.931, -0.240]\;\mathrm{km}$ and obeying a tight near-universal scaling law $\Delta X(u) \simeq -0.139\,u^{3.87}\;\mathrm{km}$ in the reduced variable $u = \kFDM/\kFmax$; and (iii) combining $X$ with the canonical compactness $C_{1.4}$ helps to break the qualitative degeneracy between DM-admixed and hyperonic stars.

The remainder of this paper is organized as follows. Section~\ref{sec:methodology} outlines the DDRMF baryonic functionals, the coupled Higgs-portal fermionic DM EoS, the hydrostatic TOV solver, and the definitions of the geometric diagnostics. Section~\ref{sec:results} presents our numerical results on the $M$--$R$ sequences, the behavior and near-universal scaling of $X$, its physical decomposition into $\dRhigh$ and $\dRlow$, the $\Mturn$ and $(X, \Mturn)$ distributions, and the compactness diagnostics ($\Cmax$ and $C_{1.4}$). Section~\ref{sec:conclusions} summarizes our conclusions.

\section{Methodology}
\label{sec:methodology}

To assess how Higgs-portal fermionic DM modifies the mass--radius curvature diagnostics across diverse nuclear-matter extrapolations, we couple three distinct DDRMF baryonic functionals to a self-consistent fermionic DM sector following the framework established in Ref.~\cite{Molla2026imprints}. Below we detail the baryonic models, the DM--nucleon interaction, the crust-core matching, the TOV integration, and the exact geometric diagnostics.

\subsection{Density-dependent relativistic mean-field models}
\label{subsec:ddrmf}

In the covariant DDRMF framework, the effective strong interaction among nucleons (protons and neutrons forming the isospin doublet $\Psi$) is mediated by the exchange of an isoscalar-scalar $\sigma$ meson ($\phi$), an isoscalar-vector $\omega$ meson ($A^{(\omega)}_\mu$), and an isovector-vector $\rho$ meson ($\mathbf{A}^{(\rho)}_\mu$). Medium modifications of the nucleon--nucleon interaction are encoded through baryon-density-dependent meson--nucleon couplings $\Gamma_M(\rho)$ ($M \in \{\sigma, \omega, \rho\}$)~\cite{Brockmann1992,Typel1999}. The nuclear-matter Lagrangian density reads
\begin{align}
    \mathcal{L}_{\mathrm{NM}} &= \bar{\Psi}\Big[\gamma^\mu\!\left(i\partial_\mu - \Gamma_\omega A^{(\omega)}_\mu - \Gamma_\rho \frac{\boldsymbol{\tau}}{2}\!\cdot\!\mathbf{A}^{(\rho)}_\mu\right) \nonumber \\
    &\quad - \left(m - \Gamma_\sigma \phi\right)\!\Big]\Psi + \frac{1}{2}\!\left(\partial_\mu\phi\partial^\mu\phi - m_\sigma^2\phi^2\right) \nonumber \\
    &\quad - \frac{1}{4}F^{(\omega)}_{\mu\nu}F^{(\omega)\mu\nu} + \frac{1}{2}m_\omega^2 A^{(\omega)}_\mu A^{(\omega)\mu} \nonumber \\
    &\quad - \frac{1}{4}\mathbf{F}^{(\rho)}_{\mu\nu}\!\cdot\!\mathbf{F}^{(\rho)\mu\nu} + \frac{1}{2}m_\rho^2 \mathbf{A}^{(\rho)}_\mu\!\cdot\!\mathbf{A}^{(\rho)\mu},
    \label{eq:L_NM}
\end{align}
where $m$ is the bare nucleon mass, $\gamma^\mu$ and $\boldsymbol{\tau}$ denote the Dirac and Pauli isospin matrices, $F^{(\omega,\rho)}_{\mu\nu} = \partial_\mu A^{(\omega,\rho)}_\nu - \partial_\nu A^{(\omega,\rho)}_\mu$ are the vector field strength tensors, and $m_\sigma$, $m_\omega$, $m_\rho$ are the respective meson masses.

In order to quantify the sensitivity of the mass--radius curvature diagnostics to the high-density nuclear parameterization, we employ three distinct DDRMF functionals:
\begin{enumerate}
    \item \textbf{DDB}~\cite{Malik2022DDB}: Introduces a single-parameter stretched-exponential density dependence for the isoscalar couplings and an exponential decay for the isovector coupling,
    \begin{align}
        \Gamma_M(\rho) &= \Gamma_{M,0}\exp\!\left[-\left(x^{a_M} - 1\right)\right], \quad (M \in \{\sigma, \omega\}), \label{eq:DDB_iso} \\
        \Gamma_\rho(\rho) &= \Gamma_{\rho,0}\exp\!\left[-a_\rho(x - 1)\right], \label{eq:DDB_rho}
    \end{align}
    where $x = \rho/\rho_0$ and $\Gamma_{M,0}$ are the couplings at nuclear saturation density $\rho_0$. This functional reproduces Dirac--Brueckner--Hartree--Fock scaling for $\rho \gtrsim 0.04\;\mathrm{fm}^{-3}$ and yields a moderately stiff nucleonic EoS ($\Mmax \simeq 2.12\,\Msun$).

    \item \textbf{DDBy}~\cite{Malik2022DDBy}: Generalizes the isovector sector by introducing an additional high-density parameter $y_\rho \in (0, 1]$ to control the suprasaturation nuclear symmetry energy and proton fraction (originally motivated by nucleonic direct Urca cooling thresholds~\cite{Malik2022DDBy,Cartaxo2026}). Specifically, our DDBy implementation adopts exponential isoscalar couplings together with the modified isovector coupling function,
    \begin{align}
        \Gamma_M(\rho) &= \Gamma_{M,0}\exp\!\left[-a_M(x - 1)\right], \quad (M \in \{\sigma, \omega\}), \label{eq:DDBy_iso} \\
        \Gamma_\rho(\rho) &= \Gamma_{\rho,0}\left(y_\rho\exp\!\left[-a_\rho(x - 1)\right] + {(1 - y_\rho)}\right),
        \label{eq:DDBy_rho}
    \end{align}
    with $y_\rho = 0.35$. Because $\Gamma_\rho(\rho)$ approaches a finite asymptotic magnitude at high density while the linear-in-$x$ isoscalar decay softens the high-density symmetric pressure relative to DDB, this parametrization yields a larger canonical radius ($R_{1.4} \simeq 13.82\;\mathrm{km}$) and a lower baseline maximum mass ($\Mmax \simeq 2.015\,\Msun$), providing an important soft-$\Mmax$, large-radius bracketing benchmark.

    \item \textbf{GDFM}~\cite{Gogelein2008,Char2023}: Adopts the generalized density-dependent functional form introduced by G{\"o}gelein \emph{et al.} \cite{Gogelein2008} with the NS parameter set of Char \emph{et al.} \cite{Char2023},
    \begin{equation}
        \Gamma_M(\rho) = a_M + \left(b_M + d_M x^3\right)e^{-c_M x}, \quad (M \in \{\sigma, \omega,\rho\}),
        \label{eq:GDFM}
    \end{equation}
     GDFM produces the stiffest high-density EoS among the three models ($\Mmax \simeq 2.24\,\Msun$) while maintaining a compact canonical radius ($R_{1.4} \simeq 12.69\;\mathrm{km}$).
\end{enumerate}

The complete parameter sets for all three DDRMF models  are listed in Table~\ref{tab:params}.

\begin{table}[t]
\caption{Parameters of the three DDRMF functionals (DDB~\cite{Malik2022DDB}, DDBy~\cite{Malik2022DDBy}, and GDFM~\cite{Gogelein2008,Char2023}) used in this work.}
\label{tab:params}
\small
\begin{tabular}{lccc}
\hline\noalign{\smallskip}
Parameter & DDB & DDBy & GDFM \\
\noalign{\smallskip}\hline\noalign{\smallskip}
$m_n\;[\mathrm{MeV}]$ & $939.565$ & $939.565$ & $938.955$ \\
$m_p\;[\mathrm{MeV}]$ & $938.272$ & $938.272$ & $938.955$ \\
$m_\sigma\;[\mathrm{MeV}]$ & $550.0$ & $550.0$ & $550.0$ \\
$m_\omega\;[\mathrm{MeV}]$ & $783.0$ & $783.0$ & $782.6$ \\
$m_\rho\;[\mathrm{MeV}]$ & $763.0$ & $763.0$ & $769.0$ \\
$\rho_0\;[\mathrm{fm}^{-3}]$ & $0.150$ & $0.150$ & $0.1619$ \\
$\Gamma_{\sigma,0}$ & $9.1804$ & $9.180$ & -- \\
$\Gamma_{\omega,0}$ & $10.9813$ & $10.981$ & -- \\
$\Gamma_{\rho,0}$ & $7.6527$ & $7.653$ & -- \\
$a_\sigma$ & $0.0864$ & $0.0864$ & $8.2255$ \\
$b_\sigma$ & -- & -- & $2.7080$ \\
$c_\sigma$ & -- & -- & $2.4777$ \\
$d_\sigma$ & -- & -- & $3.8630$ \\
$a_\omega$ & $0.0541$ & $0.0541$ & $10.4268$ \\
$b_\omega$ & -- & -- & $1.6469$ \\
$c_\omega$ & -- & -- & $6.8349$ \\
$d_\omega$ & -- & -- & $1.4458$ \\
$a_\rho$ & $0.5092$ & $0.5092$ & $0.6458$ \\
$b_\rho$ & -- & -- & $5.2033$ \\
$c_\rho$ & -- & -- & $0.4263$ \\
$d_\rho$ & -- & -- & $-0.1824$ \\
$y_\rho$ & -- & $0.35$ & -- \\
\noalign{\smallskip}\hline
\end{tabular}
\end{table}

\subsection{Higgs-portal fermionic dark matter and coupled EoS}
\label{subsec:dm_eos}

We model the dark component inside the NS core as a degenerate gas of fermionic DM particles $\chi$, taking a neutralino-like fermion (treated here as a Dirac fermion) with mass $m_\chi = 200\;\mathrm{GeV}$ as our benchmark candidate~\cite{Panotopoulos2017,Das2019,Molla2026imprints}. The DM fermion does not couple directly to nucleons. Instead, it communicates with the baryonic sector via exchange of the Standard-Model Higgs field $h$ ($m_h = 125\;\mathrm{GeV}$, vacuum expectation value $v = 246\;\mathrm{GeV}$). Retaining the quadratic Higgs potential term in the mean-field limit (as the vacuum expectation shift $h_0$ is small), the dark-sector and portal Lagrangian reads~\cite{Panotopoulos2017,Molla2026imprints}
\begin{align}
    \mathcal{L}_{\mathrm{DM}} &= \bar{\chi}\!\left(i\gamma^\mu\partial_\mu - m_\chi + y_{\mathrm{DM}} h\right)\!\chi + f\frac{m}{v}\bar{\Psi}h\Psi \nonumber \\
    &\quad + \frac{1}{2}\partial_\mu h \partial^\mu h - \frac{1}{2}m_h^2 h^2,
    \label{eq:L_DM}
\end{align}
where $y_{\mathrm{DM}}$ is the DM--Higgs Yukawa coupling and $f = 0.35$ is the effective nucleon--Higgs form factor~\cite{Cline2013}, yielding a nucleon--Higgs coupling $fm/v \simeq 1.336 \times 10^{-3}$ (evaluated with bare nucleon mass $m = 939\;\mathrm{MeV}$). For $m_\chi = 200\;\mathrm{GeV}$, the invisible Higgs decay bound (which applies only for $m_\chi < m_h/2$) is naturally bypassed~\cite{Arcadi2020}, and $y_{\mathrm{DM}} \in [0.001, 0.1]$ remains compatible with neutralino phenomenology~\cite{Murakami2001}. Throughout this study we adopt $y_{\mathrm{DM}} = 0.01$. Note that because $m_h = 125\;\mathrm{GeV}$ strongly suppresses $h_0$, the macroscopic softening of the coupled EoS is governed overwhelmingly by the heavy, nearly pressureless DM energy density $\varepsilon_{\mathrm{DM}}(\kFDM)$ rather than the small scalar-field shift, so results are insensitive to moderate variations of $y_{\mathrm{DM}}$ within $[0.001, 0.1]$~\cite{Panotopoulos2017,Das2019}.

Within the relativistic mean-field (RMF) approximation for static, homogeneous, cold ($T = 0$) matter, the meson and Higgs fields are replaced by their uniform ground-state expectation values $\sigma$, $\omega_0$, $\rho_3^0$, and $h_0$, satisfying the coupled Euler--Lagrange equations
\begin{align}
m_\sigma^2\,\sigma &=\Gamma_{\sigma}\langle\bar{\psi}\psi\rangle = \Gamma_{\sigma}\rho_s, \label{eq:sigma}\\
m_\omega^2\,\omega_0 &=\Gamma_{\omega}\langle\bar{\psi}\gamma_{0}\psi\rangle=\Gamma_{\omega}\rho, \label{eq:omega}\\
m_\rho^2\,\rho^{0}_3 &=\frac{1}{2}\Gamma_{\rho}\langle\bar{\psi}\gamma_{0}\tau_{3}\psi\rangle,\\
m_h^2 h_0 &= y_{\mathrm{DM}}\rho_s^{\mathrm{DM}} + f\frac{m}{v}\rho_s
\label{eq:field_eqs}
\end{align}
where $\rho=\langle\bar{\psi}\gamma_{0}\psi\rangle$ is the total baryon number density, $\rho_s = \langle\bar{\psi}\psi\rangle$ is the nucleonic scalar density, and $\rho_s^{\mathrm{DM}}$ is the DM scalar density. They are given as,
\begin{align}
\rho&=\langle\bar{\psi}\gamma_{0}\psi\rangle =\frac{\gamma}{(2\pi)^{3}} \sum_{B=n,p} \int_{0}^{k_{FB}} k^{2}\,dk,\\
\rho_s&=\langle\bar{\psi}\psi\rangle=\frac{\gamma}{(2\pi)^{3}} \sum_{B=n,p} \int_{0}^{k_{FB}} \frac{m^{*}k^{2}}{\sqrt{m^{*2}+k^{2}}}\,dk, \\
\rho_s^{\rm DM}&=\langle\bar\chi\chi\rangle=\frac{\gamma}{(2\pi)^3}\int_0^{k_F^{DM}}\!\!dk\,\frac{m_\chi^*\,k^2}{\sqrt{k^2+m_\chi^{*2}}}
\label{eq:rhos}
\end{align}
with spin degeneracy $\gamma = 2$ and effective masses
\begin{equation}
    m^* = m - \Gamma_\sigma \sigma - f\frac{m}{v}h_0, \qquad m_\chi^* = m_\chi - y_{\mathrm{DM}} h_0.
    \label{eq:eff_masses}
\end{equation}
The density dependence of $\Gamma_M(\rho)$ generates the rearrangement self-energy~\cite{Typel1999}
\begin{align}
\Sigma'=\sum_{B=n,p}\Big[&\frac{\partial\Gamma_\omega}{\partial \rho_B}\,\omega_0\,\rho_B+\frac{\partial\Gamma_\rho}{\partial \rho_B}\,\rho_3^{0}\,\tau_{3B}\,\rho_B \nonumber\\
&-\frac{\partial\Gamma_\sigma}{\partial \rho_B}\,\sigma\,\rho_{sB}\Big] .
\label{eq:rearrangement}
\end{align}
which enters the nucleon chemical potentials
\begin{equation}
\mu_B = \sqrt{k_{FB}^2 + (m^*)^2} + \Gamma_\omega\omega_0 + \Gamma_\rho \tau_{3B}\rho_3^0 + \Sigma'
\end{equation}
($\tau_{3p} = +1/2$, $\tau_{3n} = -1/2$) and guarantees thermodynamic consistency. Including electrons and muons ($l = e, \mu$), the conditions of $\beta$-equilibrium ($\mu_n = \mu_p + \mu_e$, $\mu_\mu = \mu_e$) and electric charge neutrality ($\rho_p = \rho_e + \rho_\mu$) close the algebraic system at each baryon density $\rho$ ($\rho=\rho_{n}+\rho_p$).

From the energy-momentum tensor of the total Lagrangian $\mathcal{L} = \mathcal{L}_{\mathrm{NM}} + \mathcal{L}_{\mathrm{DM}} + \mathcal{L}_{\mathrm{lep}}$, the total energy density $\varepsilon$ and pressure $P$ of the DM-admixed NS core are obtained as
\begin{align}
    \varepsilon &= \sum_{B=n,p}\frac{1}{\pi^2}\int_0^{k_{FB}} k^2\sqrt{k^2 + (m^*)^2}\,dk \nonumber \\
    &\quad + \sum_{l=e,\mu}\frac{1}{\pi^2}\int_0^{k_{Fl}} k^2\sqrt{k^2 + m_l^2}\,dk \nonumber \\
    &\quad + \frac{1}{\pi^2}\int_0^{\kFDM} k^2\sqrt{k^2 + (m_\chi^*)^2}\,dk \nonumber \\
    &\quad + \frac{1}{2}m_\sigma^2\sigma^2 + \frac{1}{2}m_\omega^2\omega_0^2 + \frac{1}{2}m_\rho^2(\rho_3^0)^2 + \frac{1}{2}m_h^2 h_0^2,
    \label{eq:eps_tot}
\end{align}
\begin{align}
    P &= \sum_{B=n,p}\frac{1}{3\pi^2}\int_0^{k_{FB}} \frac{k^4}{\sqrt{k^2 + (m^*)^2}}\,dk \nonumber \\
    &\quad + \sum_{l=e,\mu}\frac{1}{3\pi^2}\int_0^{k_{Fl}} \frac{k^4}{\sqrt{k^2 + m_l^2}}\,dk \nonumber \\
    &\quad + \frac{1}{3\pi^2}\int_0^{\kFDM} \frac{k^4}{\sqrt{k^2 + (m_\chi^*)^2}}\,dk \nonumber \\
    &\quad - \frac{1}{2}m_\sigma^2\sigma^2 + \frac{1}{2}m_\omega^2\omega_0^2 + \frac{1}{2}m_\rho^2(\rho_3^0)^2 \nonumber \\
    &\quad - \frac{1}{2}m_h^2 h_0^2 + \rho\Sigma'.
    \label{eq:P_tot}
\end{align}

Because the DM number density inside a NS depends on its poorly known capture history and galactic environment, we treat the DM Fermi momentum $\kFDM$ as a continuous control parameter spanning $\kFDM \in [0.00, 0.06]\;\mathrm{GeV}$~\cite{Panotopoulos2017,Das2019,Molla2026imprints}. Via $\rho_{\mathrm{DM}} = (\kFDM)^3/(3\pi^2)$, this interval covers $\rho_{\mathrm{DM}} = 0$ up to $\rho_{\mathrm{DM}} \simeq 9.5 \times 10^{-4}\;\mathrm{fm}^{-3} \approx 6 \times 10^{-3}\,\rho_0$, bracketing the canonical capture estimate $\kFDM \sim 0.033\;\mathrm{GeV}$ ($\rho_{\mathrm{DM}} \sim 10^{-3}\rho_0$, corresponding to a DM mass fraction of order $\sim 1/6$~\cite{Panotopoulos2017}). For each of the three DDRMF functionals, we solve Eqs.~\eqref{eq:sigma}--\eqref{eq:P_tot} self-consistently over $5{,}000$ uniformly spaced values of $\kFDM$ (step $\Delta\kFDM = 1.20 \times 10^{-5}\;\mathrm{GeV}$), generating a catalog of $15{,}000$ DM-admixed EoSs. At $\kFDM = 0$, the DM Fermi-gas contribution vanishes identically while the residual nucleon--Higgs exchange term ($f m/v$) produces a negligible correction suppressed by $m_h^{-2}$, serving as our DM-free baseline. Each core EoS is computed from $\rho = 0.04\;\mathrm{fm}^{-3}$ upward in steps of $0.006\;\mathrm{fm}^{-3}$ and smoothly matched to an outer crust table connected via a polytropic inner-crust interpolation~\cite{Carriere2003,Huang2024CompactObject}, ensuring strict thermodynamic monotonicity ($dP/d\varepsilon > 0$) across every tabulated EoS.

\subsection{Hydrostatic structure and geometric diagnostics}
\label{subsec:tov_diag}

For each of the $15{,}000$ EoSs, static, spherically symmetric stellar configurations are determined by integrating the Tolman--Oppenheimer--Volkoff (TOV) equations~\cite{Tolman1939,Oppenheimer1939} (in geometric units $G = c = 1$),
\begin{align}
    \frac{dm}{dr} &= 4\pi r^2 \varepsilon(r), \label{eq:tov_m} \\
    \frac{dP}{dr} &= -\frac{\left[\varepsilon(r) + P(r)\right]\left[m(r) + 4\pi r^3 P(r)\right]}{r\left[r - 2m(r)\right]}, \label{eq:tov_P}
\end{align}
from the stellar center ($r \to 0$, $m(0)=0$, $\varepsilon(0)=\varepsilon_c$) outward until the surface condition $\left(P(r=R)=0\right)$ defines the gravitational mass $M = m(R)$ and surface radius ($r=R$).

From each stable $M(R)$ sequence (up to the maximum-mass configuration $\Mmax$ where $\partial M/\partial\varepsilon_c = 0$), we extract the exact suite of geometric diagnostics introduced by Malik \emph{et al.}~\cite{Malik2026quark}:
\begin{enumerate}
    \item \textbf{Radius-contrast observable $X$}: For every EoS sustaining $\Mmax \ge 2.0\,\Msun$, we linearly interpolate $R(M)$ at $1.4$, $1.6$, and $2.0\,\Msun$ and evaluate
    \begin{align}
        X &= \left[R(2.0) - R(1.6)\right] - \left[R(1.6) - R(1.4)\right] \nonumber \\
          &\equiv \dRhigh - \dRlow,
        \label{eq:X_def}
    \end{align}
    which compares the high-mass radius contraction $\dRhigh \equiv R(2.0) - R(1.6)$ against the intermediate-mass radius change $\dRlow \equiv R(1.6) - R(1.4)$ and is directly proportional to the discrete second derivative (curvature) of $R(M)$ around $1.6\,\Msun$. Whenever DM softening pushes $\Mmax < 2.0\,\Msun$, $R(2.0)$ ceases to exist and $X$ is right-censored (undefined).

    \item \textbf{Radius-maximum turning point \\ ($\Mturn, \Rturn, \Cturn$)}: Following Ref.~\cite{Malik2026quark}, we identify the highest-mass local radius maximum ($dR/dM = 0$) along the stable branch above $1.0\,\Msun$, recording its mass $\Mturn$, radius $\Rturn$, and compactness $\Cturn = G\Mturn/(\Rturn c^2)$. Because $R(M)$ is nearly vertical near the turning point, finite radial stepping ($\Delta r = 0.005\;\mathrm{km}$) and central-density grid discretization introduce a small numerical spread ($\sim 0.05$--$0.1\,\Msun$) in individual grid-picked $\Mturn$ estimates. We verify all ensemble trends using both the raw grid-derived catalog summaries and local quadratic fits to $R(M)$.

    \item \textbf{Compactness diagnostics ($\Cmax$ and $C_{1.4}$)}: We compute the maximum-mass compactness $\Cmax = G\Mmax/[R(\Mmax)c^2]$ as well as the canonical $1.4\,\Msun$ compactness $C_{1.4} = G(1.4\,\Msun)/(R_{1.4}c^2)$ to examine how DM-admixed stars map relative to the nucleonic, hyperonic, and hybrid compactness domains of Ref.~\cite{Malik2026quark}.
\end{enumerate}

\section{Results and Discussion}
\label{sec:results}

\subsection{Mass--radius sequences, observational constraints, and $2.0\,\Msun$ censoring}
\label{subsec:mr_censoring}

\begin{figure*}[t]
    \centering
    \includegraphics[width=\textwidth]{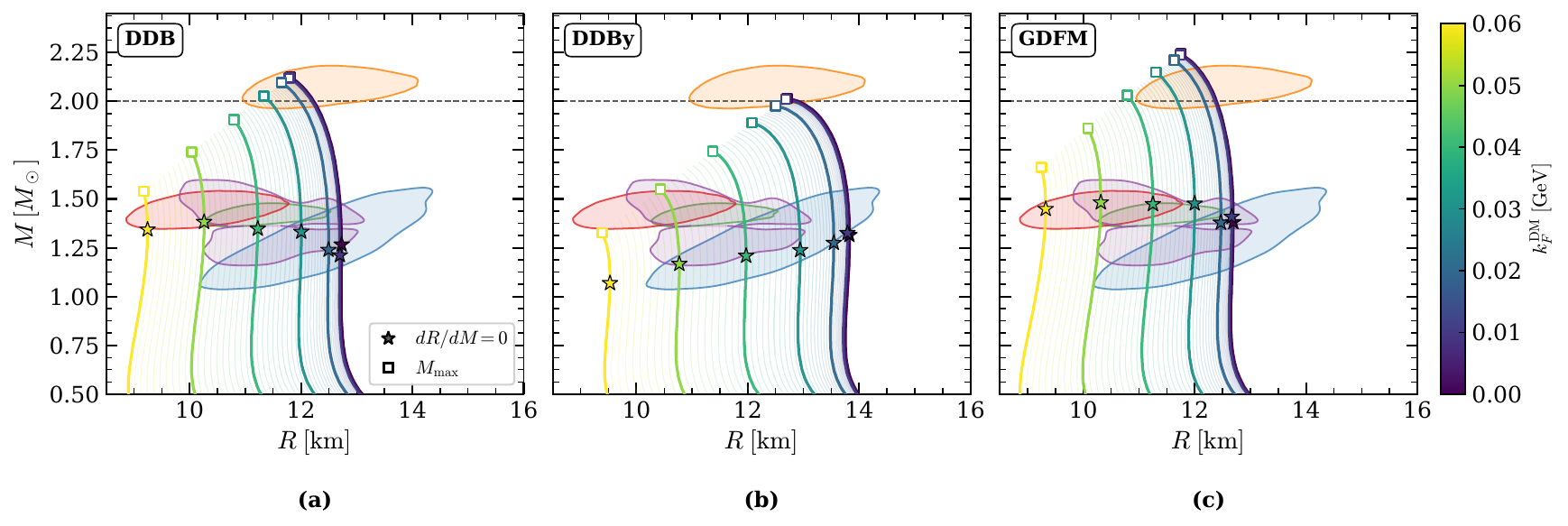}
    \caption{Mass--radius relations for Higgs-portal fermionic DM-admixed NSs computed with the (a) DDB, (b) DDBy, and (c) GDFM DDRMF functionals over $\kFDM \in [0.00, 0.06]\;\mathrm{GeV}$ (color scale). Thin background curves sample the continuous DM sweep, while bold curves highlight representative steps $\kFDM = 0.00, 0.01, \dots, 0.06\;\mathrm{GeV}$. Filled stars locate the maximum-radius turning point ($dR/dM = 0$ above $1.0\,\Msun$) and open squares mark the maximum-mass configuration $\Mmax$. Shaded contours display $1\sigma$ observational credible regions from NICER for PSR~J0030+0451~\cite{Riley2019} (blue), PSR~J0740+6620~\cite{Riley2021} (orange), PSR~J0437$-$4715~\cite{Choudhury2024} (green), and PSR~J0614$-$3329~\cite{Mauviard2025} (red), together with GW170817~\cite{Abbott2018} (purple). The horizontal dashed line indicates the $2.0\,\Msun$ mass threshold required for evaluating $X$.}
    \label{fig:MR_all}
\end{figure*}

Figure~\ref{fig:MR_all} displays the $M$--$R$ sequences for DDB, DDBy, and GDFM across the full DM Fermi momentum sweep $\kFDM \in [0.00, 0.06]\;\mathrm{GeV}$, overlaid with the $1\sigma$ observational posteriors from NICER (PSR~J0030+0451, PSR~J0740+6620, PSR~J0437$-$4715, and PSR~J0614$-$3329) and GW170817. Consistent with earlier Higgs-portal studies~\cite{Panotopoulos2017,Das2019,Molla2026imprints}, adding heavy fermionic DM softens the EoS uniformly across all three nuclear models. This is due to $m_\chi = 200\;\mathrm{GeV} \gg \kFDM$, which makes the DM component nonrelativistic ($P_{\mathrm{DM}}/\varepsilon_{\mathrm{DM}} \sim (\kFDM)^2/(5m_\chi^2) \lesssim 2 \times 10^{-8}$) and adds substantial gravitational energy density with virtually zero compensating degeneracy pressure. Consequently, both $\Mmax$ and the stellar radius at fixed mass decrease monotonically as $\kFDM$ increases.

Table~\ref{tab:benchmarks} compiles the quantitative evolution of $\Mmax$, $R_{1.4}$, $R_{1.6}$, $R_{2.0}$, $\dRlow$, $\dRhigh$, $X$, $\Mturn$, $C_{1.4}$, and $\Cmax$ at benchmark values of $\kFDM$ for each functional. In the DM-free baseline ($\kFDM = 0$), GDFM yields the highest maximum mass ($\Mmax = 2.243\,\Msun$, $R_{1.4} = 12.694\;\mathrm{km}$), followed by DDB ($\Mmax = 2.124\,\Msun$, $R_{1.4} = 12.715\;\mathrm{km}$), while DDBy sits just above the two-solar-mass floor with a substantially larger radius ($\Mmax = 2.015\,\Msun$, $R_{1.4} = 13.820\;\mathrm{km}$). At low to moderate DM abundances, both DDB and GDFM pass comfortably through the $1\sigma$ contours of PSR~J0740+6620 (orange), PSR~J0030+0451 (blue), PSR~J0437$-$4715 (green), and GW170817 (purple), and even intersect the compact edge-on pulsar PSR~J0614$-$3329 (red) once $\kFDM \simeq 0.03$--$0.04\;\mathrm{GeV}$ reduces $R_{1.4}$ toward $\sim 11.1$--$11.8\;\mathrm{km}$. By contrast, at $\kFDM = 0.06\;\mathrm{GeV}$, all three functionals suffer severe compactification and fall well below $2.0\,\Msun$ ($\Mmax = 1.540$, $1.326$, and $1.662\,\Msun$ for DDB, DDBy, and GDFM, respectively; for DDBy even $1.4\,\Msun$ stars cease to exist above $\kFDM = 0.0567\;\mathrm{GeV}$).

\begin{table*}[t]
\caption{Evolution of macroscopic stellar properties and mass--radius curvature diagnostics at selected DM Fermi momenta $\kFDM$ for the DDB, DDBy, and GDFM models. Listed quantities are the maximum mass $\Mmax$, radii at $1.4$, $1.6$, and $2.0\,\Msun$, the lower and upper radius differences $\dRlow = R(1.6)-R(1.4)$ and $\dRhigh = R(2.0)-R(1.6)$, the radius contrast $X = \dRhigh - \dRlow$, the turning-point mass $\Mturn$, canonical compactness $C_{1.4}=\frac{G\times1.4M_{\odot}}{R(1.4)c^2}$, and maximum-mass compactness $C_{max}=\frac{GM_{max}}{R(M_{max})c^2}$. The starred row for each model corresponds to the $2.0\,\Msun$ survival boundary $\kFmax$ above which $X$ is censored (indicated by dashes).}
\label{tab:benchmarks}
\footnotesize
\setlength{\tabcolsep}{4pt}
\begin{tabular}{lccccccccccc}
\hline\noalign{\smallskip}
Model & $\kFDM$ & $\Mmax$ & $R_{1.4}$ & $R_{1.6}$ & $R_{2.0}$ & $\dRlow$ & $\dRhigh$ & $X$ & $\Mturn$ & $C_{1.4}$ & $\Cmax$ \\
 & $[\mathrm{GeV}]$ & $[\Msun]$ & $[\mathrm{km}]$ & $[\mathrm{km}]$ & $[\mathrm{km}]$ & $[\mathrm{km}]$ & $[\mathrm{km}]$ & $[\mathrm{km}]$ & $[\Msun]$ & & \\
\noalign{\smallskip}\hline\noalign{\smallskip}
DDB & $0.0000$ & $2.124$ & $12.715$ & $12.657$ & $12.232$ & $-0.058$ & $-0.425$ & $-0.367$ & $1.241$ & $0.1626$ & $0.2656$ \\
    & $0.0100$ & $2.120$ & $12.686$ & $12.628$ & $12.199$ & $-0.058$ & $-0.429$ & $-0.371$ & $1.282$ & $0.1630$ & $0.2655$ \\
    & $0.0200$ & $2.097$ & $12.488$ & $12.432$ & $11.986$ & $-0.056$ & $-0.446$ & $-0.390$ & $1.269$ & $0.1655$ & $0.2657$ \\
    & $0.0250$ & $2.066$ & $12.285$ & $12.235$ & $11.760$ & $-0.050$ & $-0.475$ & $-0.425$ & $1.377$ & $0.1683$ & $0.2646$ \\
    & $0.0300$ & $2.028$ & $12.005$ & $11.955$ & $11.437$ & $-0.050$ & $-0.518$ & $-0.467$ & $1.311$ & $0.1722$ & $0.2640$ \\
    & $0.0325^*$ & $2.000$ & $11.835$ & $11.787$ & $11.230$ & $-0.048$ & $-0.557$ & $-0.509$ & $1.328$ & $0.1747$ & $0.2630$ \\
    & $0.0450$ & $1.825$ & $10.770$ & $10.713$ & -- & $-0.057$ & -- & -- & $1.384$ & $0.1919$ & $0.2582$ \\
    & $0.0600$ & $1.540$ & $9.240$ & -- & -- & -- & -- & -- & $1.347$ & $0.2237$ & $0.2466$ \\
\noalign{\smallskip}\hline\noalign{\smallskip}
DDBy & $0.0000$ & $2.015$ & $13.820$ & $13.749$ & $12.909$ & $-0.071$ & $-0.840$ & $-0.769$ & $1.315$ & $0.1496$ & $0.2342$ \\
     & $0.0050$ & $2.015$ & $13.815$ & $13.743$ & $12.900$ & $-0.071$ & $-0.843$ & $-0.772$ & $1.357$ & $0.1496$ & $0.2343$ \\
     & $0.0100$ & $2.010$ & $13.782$ & $13.708$ & $12.832$ & $-0.074$ & $-0.877$ & $-0.803$ & $1.260$ & $0.1500$ & $0.2341$ \\
     & $0.0140$ & $2.002$ & $13.720$ & $13.645$ & $12.667$ & $-0.075$ & $-0.978$ & $-0.903$ & $1.328$ & $0.1507$ & $0.2338$ \\
     & $0.0146^*$ & $2.000$ & $13.710$ & $13.632$ & $12.632$ & $-0.075$ & $-1.000$ & $-0.926$ & $1.325$ & $0.1508$ & $0.2339$ \\
     & $0.0300$ & $1.891$ & $12.925$ & $12.820$ & -- & $-0.105$ & -- & -- & $1.217$ & $0.1599$ & $0.2312$ \\
     & $0.0500$ & $1.550$ & $10.692$ & -- & -- & -- & -- & -- & $1.202$ & $0.1933$ & $0.2194$ \\
     & $0.0600$ & $1.326$ & -- & -- & -- & -- & -- & -- & $1.080$ & -- & $0.2087$ \\
\noalign{\smallskip}\hline\noalign{\smallskip}
GDFM & $0.0000$ & $2.243$ & $12.694$ & $12.668$ & $12.396$ & $-0.025$ & $-0.273$ & $-0.248$ & $1.393$ & $0.1629$ & $0.2817$ \\
     & $0.0100$ & $2.239$ & $12.665$ & $12.637$ & $12.367$ & $-0.028$ & $-0.270$ & $-0.243$ & $1.437$ & $0.1632$ & $0.2816$ \\
     & $0.0200$ & $2.211$ & $12.475$ & $12.450$ & $12.174$ & $-0.025$ & $-0.276$ & $-0.251$ & $1.400$ & $0.1657$ & $0.2808$ \\
     & $0.0300$ & $2.150$ & $12.000$ & $11.985$ & $11.696$ & $-0.015$ & $-0.289$ & $-0.274$ & $1.451$ & $0.1723$ & $0.2808$ \\
     & $0.0350$ & $2.098$ & $11.655$ & $11.641$ & $11.328$ & $-0.014$ & $-0.313$ & $-0.299$ & $1.559$ & $0.1774$ & $0.2799$ \\
     & $0.0400$ & $2.032$ & $11.247$ & $11.237$ & $10.875$ & $-0.010$ & $-0.361$ & $-0.353$ & $1.443$ & $0.1838$ & $0.2781$ \\
     & $0.0419^*$ & $2.000$ & $11.079$ & $11.069$ & $10.670$ & $-0.007$ & $-0.397$ & $-0.390$ & $1.530$ & $0.1866$ & $0.2766$ \\
     & $0.0600$ & $1.662$ & $9.320$ & $9.298$ & -- & $-0.022$ & -- & -- & $1.451$ & $0.2218$ & $0.2655$ \\
\noalign{\smallskip}\hline
\end{tabular}
\end{table*}

This monotonic reduction of $\Mmax$ establishes a sharp model-dependent censoring threshold $\kFmax$ beyond which the EoS fails to support a $2.0\,\Msun$ NS and $X$ becomes undefined:
\begin{enumerate}
    \renewcommand\labelenumi{(\roman{enumi})}
    \item \textbf{DDB}: $\kFmax = 0.0325\;\mathrm{GeV}$ ($\rho_{\mathrm{DM},\max} = 1.51 \times 10^{-4}\;\mathrm{fm}^{-3}$), retaining $2{,}709/5{,}000$ ($54.18\%$) eligible EoSs.
    \item \textbf{DDBy}: $\kFmax = 0.0146\;\mathrm{GeV}$ ($\rho_{\mathrm{DM},\max} = 1.36 \times 10^{-5}\;\mathrm{fm}^{-3}$), retaining $1{,}215/5{,}000$ ($24.30\%$) eligible EoSs.
    \item \textbf{GDFM}: $\kFmax = 0.0419\;\mathrm{GeV}$ ($\rho_{\mathrm{DM},\max} = 3.24 \times 10^{-4}\;\mathrm{fm}^{-3}$), retaining $3{,}494/5{,}000$ ($69.88\%$) eligible EoSs.
\end{enumerate}
Across the combined $15{,}000$-EoS catalog, exactly $7{,}418$ configurations ($49.45\%$) sustain $\Mmax \ge 2.0\,\Msun$ and enter the evaluation of $X$. Notably, requiring $R_{1.4} \ge 11.0\;\mathrm{km}$ (matching the lower edge of the NICER canonical-radius band) permits DM up to $\kFDM \simeq 0.0425$, $0.0476$, and $0.0428\;\mathrm{GeV}$ for DDB, DDBy, and GDFM, respectively. Thus, for all three functionals considered here, the $2.0\,\Msun$ pulsar mass bound sets the strictest upper limit on the Higgs-portal DM content.

\subsection{Range and near-universal scaling of $X$ in DM-admixed NSs}
\label{subsec:X_results}

\begin{figure*}[t]
    \centering
    \includegraphics[width=\textwidth]{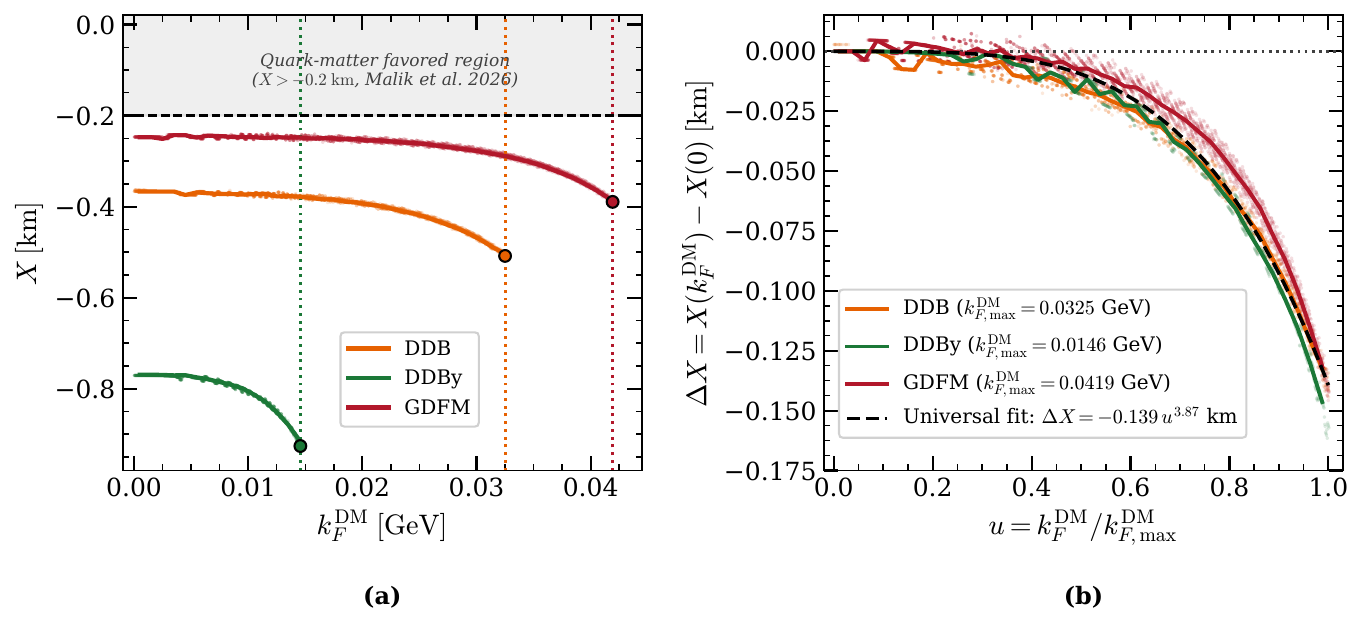}
    \caption{(a) Radius-contrast observable $X = [R(2.0)-R(1.6)] - [R(1.6)-R(1.4)]$ as a function of DM Fermi momentum $\kFDM$ for DDB (orange), DDBy (green), and GDFM (crimson), across all $7{,}418$ EoSs sustaining $\Mmax \ge 2.0\,\Msun$. Filled circles and vertical dotted lines mark each model's $2.0\,\Msun$ censoring boundary $\kFmax$. The horizontal dashed line and grey band mark the quark-matter criterion $X > -0.2\;\mathrm{km}$ of Ref.~\cite{Malik2026quark}. (b) DM-induced shift $\Delta X(u) = X(\kFDM) - X(0)$ plotted against the reduced DM Fermi momentum $u = \kFDM/\kFmax$. All three functionals collapse onto the near-universal power law $\Delta X(u) = -0.139\,u^{3.87}\;\mathrm{km}$ (black dashed line, root-mean-squared error ($\mathrm{RMSE}$) $= 0.0056\;\mathrm{km}$).}
    \label{fig:X_vs_kF}
\end{figure*}

Figure~\ref{fig:X_vs_kF}(a) presents the core result of this investigation: the dependence of the radius-contrast observable $X$ on the DM Fermi momentum $\kFDM$ across all three DDRMF models. Two immediate and striking features emerge:

First, \emph{every single DM-admixed configuration in our catalog lies strictly below the quark-matter criterion $X = -0.2\;\mathrm{km}$}. Even at $\kFDM = 0\, GeV$, the stiffest model (GDFM) starts at $X(0) = -0.248\;\mathrm{km}$, followed by DDB at $X(0) = -0.367\;\mathrm{km}$ and DDBy at $X(0) = -0.769\;\mathrm{km}$. More importantly, as $\kFDM$ increases from zero toward $\kFmax$, \emph{DM drives $X$ monotonically downward---strictly away from the quark-matter region $X > -0.2\;\mathrm{km}$}. Specifically, across the $2.0\,\Msun$-eligible catalog:
\begin{enumerate}
    \renewcommand{\labelenumi}{(\roman{enumi})}
    \item \textbf{DDB}: $X \in [-0.511, -0.364]\;\mathrm{km}$, median $-0.383\;\mathrm{km}$, interquartile range (IQR) $[-0.415, -0.372]\;\mathrm{km}$.
    \item \textbf{DDBy}: $X \in [-0.931, -0.769]\;\mathrm{km}$, median $-0.782\;\mathrm{km}$, IQR $[-0.820, -0.771]\;\mathrm{km}$.
    \item \textbf{GDFM}: $X \in [-0.393, -0.240]\;\mathrm{km}$, median $-0.256\;\mathrm{km}$, IQR $[-0.284, -0.248]\;\mathrm{km}$.
\end{enumerate}
Pooling all $7{,}418$ valid DM-admixed configurations yields an overall range of
\begin{equation}
    X_{\mathrm{DM}} \in [-0.931, -0.240]\;\mathrm{km},
\end{equation}
with a pooled median of $-0.368\;\mathrm{km}$ (IQR $[-0.418, -0.257]\;\mathrm{km}$; $5\text{th}$--$95\text{th}$ percentile $[-0.809, -0.245]\;\mathrm{km}$) and an equal-model-weighted median of $-0.383\;\mathrm{km}$ (IQR $[-0.771, -0.285]\;\mathrm{km}$). Restricting to clearly DM-rich configurations ($\kFDM \ge 0.02\;\mathrm{GeV}$, where DDBy is already censored) gives $X \in [-0.511, -0.390]\;\mathrm{km}$ for DDB and $X \in [-0.393, -0.247]\;\mathrm{km}$ for GDFM. For $\kFDM \ge 0.03\;\mathrm{GeV}$ (near the canonical capture benchmark $\kFDM \sim 0.033\;\mathrm{GeV}$), the allowed bands narrow further to $[-0.511, -0.463]\;\mathrm{km}$ (DDB) and $[-0.393, -0.272]\;\mathrm{km}$ (GDFM). Across all $7{,}418$ configurations, the fraction satisfying $X > -0.2\;\mathrm{km}$ is identically zero ($0\%$).

Second, although the three nuclear models differ by more than a factor of three in their baseline values $X(0)$ and by nearly a factor of three in their survival cutoffs $\kFmax$, the \emph{total DM-induced downward shift} up to the $2.0\,\Msun$ boundary is remarkably uniform across all three functionals:
\begin{equation}
    \Delta X_{\max} \equiv X_{\min} - X(0) =
    \begin{cases}
        -0.144\;\mathrm{km} & (\text{DDB}), \\
        -0.161\;\mathrm{km} & (\text{DDBy}), \\
        -0.146\;\mathrm{km} & (\text{GDFM}).
    \end{cases}
    \label{eq:dX_max}
\end{equation}
Motivated by this near-constancy, Fig.~\ref{fig:X_vs_kF}(b) plots the DM-induced shift $\Delta X \equiv X(\kFDM) - X(0)$ against the dimensionless reduced DM Fermi momentum $u \equiv \kFDM / \kFmax \in [0, 1]$. Remarkably, all three curves collapse onto a single, model-independent trajectory well described by the two-parameter power law
\begin{equation}
    \Delta X(u) = -0.139\,u^{3.87}\;\mathrm{km}, \qquad u \equiv \frac{\kFDM}{\kFmax},
    \label{eq:universal_dX}
\end{equation}
with a pooled root-mean-square error ($\mathrm{RMSE}$) of only $0.0056\;\mathrm{km}$ ($0.0047$, $0.0053$, and $0.0066\;\mathrm{km}$ when evaluated individually on DDB, DDBy, and GDFM, respectively; maximum residual $\le 0.024\;\mathrm{km}$). This universal relation complements the normalized scaling laws for $\Mmax$, $R_{1.4}$, and $\Lambda_{1.4}$ reported in Ref.~\cite{Molla2026imprints}. It has a transparent physical origin: the leading DM energy density scales as $\varepsilon_{\mathrm{DM}} \simeq m_\chi (\kFDM)^3/(3\pi^2) \propto u^3$, while the nonlinear steepening of $dR/dM \to -\infty$ as $\Mmax(u) \to 2.0\,\Msun$ ($u \to 1$) elevates the effective exponent slightly above $3$ to $\alpha \simeq 3.87$. Thus, given any nucleonic DDRMF baseline $X(0)$ and its $2.0\,\Msun$ DM cutoff $\kFmax$, Eq.~\eqref{eq:universal_dX} predicts the DM-induced curvature shift to within $\sim 6\;\mathrm{m}$ without re-solving the full coupled TOV sequence.

\begin{figure}[t]
    \centering
    \includegraphics[width=\columnwidth]{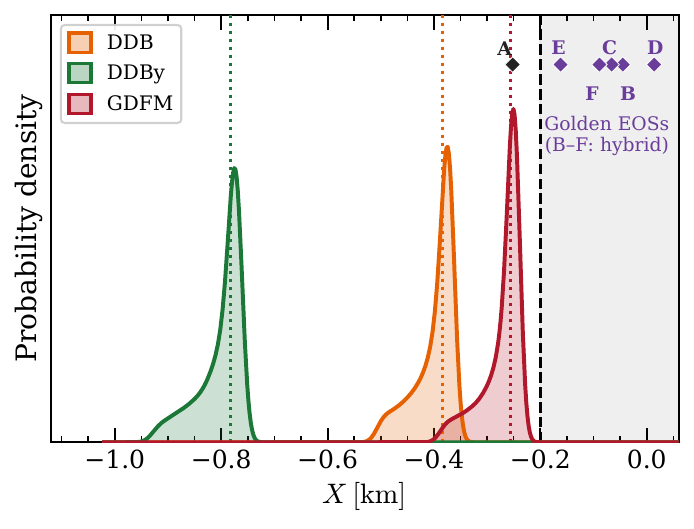}
    \caption{Distributions of $X$ across the $2.0\,\Msun$-eligible DM-admixed ensembles for DDB (orange), DDBy (green), and GDFM (crimson). Dotted vertical lines mark model medians ($-0.383$, $-0.782$, and $-0.256\;\mathrm{km}$), while the dashed black line indicates the quark-matter criterion $X = -0.2\;\mathrm{km}$ (shaded grey region to the right). Diamonds near the top mark the six nonparametric ``golden'' EoSs A--F of Ecker \emph{et al.}~\cite{Ecker2025} as evaluated in Ref.~\cite{Malik2026quark}. Golden EoSs B--F (purple) lie entirely to the right of $X = -0.2\;\mathrm{km}$ and outside all DM-admixed support.}
    \label{fig:X_pdf}
\end{figure}

Figure~\ref{fig:X_pdf} displays the probability density distributions of $X$ for the three DM-admixed ensembles under uniform sampling of $\kFDM$, directly juxtaposed against the quark-matter boundary $X = -0.2\;\mathrm{km}$ and the six nonparametric ``golden'' EoSs A--F of Ecker \emph{et al.}~\cite{Ecker2025} (tabulated in Table~S1 of Ref.~\cite{Malik2026quark}). Each DM-admixed distribution exhibits a sharp peak near its DM-free value $X(0)$ accompanied by a pronounced left-skewed tail extending $\sim 0.15\;\mathrm{km}$ toward more negative $X$ as $\kFDM \to \kFmax$. This left-skewness reflects the $u^{3.87}$ dependence in Eq.~\eqref{eq:universal_dX}. Over the first half of the viable $\kFDM$ range ($u \lesssim 0.5$), $X$ changes by less than $0.016\;\mathrm{km}$, whereas the upper half ($0.5 \lesssim u \le 1$) drives a rapid negative excursion. Crucially, the five golden EoSs B--F identified in Ref.~\cite{Malik2026quark} as favoring quark matter ($X = -0.045, -0.066, +0.014, -0.162$, and $-0.089\;\mathrm{km}$, respectively) all lie strictly to the right of $X = -0.2\;\mathrm{km}$ and completely clear of the DM-admixed distributions. Only golden EoS~A ($X = -0.252\;\mathrm{km}$, which lacks a turning point above $1\,\Msun$ and was classified as likely nucleonic in Ref.~\cite{Malik2026quark}) falls near the GDFM peak. Table~\ref{tab:comparison} summarizes our ensemble-level statistics alongside the nucleonic, hyperonic, and hybrid benchmarks of Malik \emph{et al.}~\cite{Malik2026quark}.

\begin{table*}[t]
\caption{Ensemble-level summary of DM-admixed NS diagnostics across DDB, DDBy, GDFM, and the pooled $15{,}000$-EoS catalog, compared with the nucleonic, hyperonic, and hybrid ensembles of Malik \emph{et al.}~\cite{Malik2026quark} and the five hybrid-favored golden EoSs B--F of Ecker \emph{et al.}~\cite{Ecker2025}. Reported quantities include the number (and fraction) of EoSs sustaining $\Mmax \ge 2.0\,\Msun$, the $2.0\,\Msun$ cutoff $\kFmax$, the range and median (IQR in text) of $X$, the range and median of $\Mturn$ and $\Cmax$, and the fractions $f_{X>-0.2} \equiv P(X > -0.2\;\mathrm{km})$ and $f_{M>1.7} \equiv P(\Mturn > 1.7\,\Msun)$ exceeding the quark-matter thresholds. $^{a}$In Ref.~\cite{Malik2026quark}, NJL-based hybrid EoSs overlap the hyperonic $\Cmax$ range ($0.24$--$0.28$), whereas MFTQCD hybrid EoSs peak narrowly atop the nucleonic band ($\sim 0.28$).}
\label{tab:comparison}
\scriptsize
\setlength{\tabcolsep}{2.5pt}
\begin{tabular}{lccccccc}
\hline\noalign{\smallskip}
Ensemble & Valid $X$ & $\kFmax$ & $X$ range [med.] & $\Mturn$ range [med.] & $\Cmax$ range [med.] & $f_{X>-0.2}$ & $f_{M>1.7}$ \\
 & $N$ ($\%$) & $[\mathrm{GeV}]$ & $[\mathrm{km}]$ & $[\Msun]$ & & $[\%]$ & $[\%]$ \\
\noalign{\smallskip}\hline\noalign{\smallskip}
DDB (DM) & $2{,}709$ ($54.2$) & $0.0325$ & $[-0.511,-0.364]$ [$-0.383$] & $[1.06,1.46]$ [$1.34$] & $[0.247,0.266]$ [$0.264$] & $0.0$ & $0.0$ \\
DDBy (DM) & $1{,}215$ ($24.3$) & $0.0146$ & $[-0.931,-0.769]$ [$-0.782$] & $[1.05,1.40]$ [$1.25$] & $[0.209,0.234]$ [$0.231$] & $0.0$ & $0.0$ \\
GDFM (DM) & $3{,}494$ ($69.9$) & $0.0419$ & $[-0.393,-0.240]$ [$-0.256$] & $[1.31,1.57]$ [$1.47$] & $[0.265,0.282]$ [$0.280$] & $0.0$ & $0.0$ \\
\textbf{Pooled DM} & $\mathbf{7{,}418}$ ($\mathbf{49.5}$) & -- & $\mathbf{[-0.931,-0.240]}$ [$\mathbf{-0.368}$] & $\mathbf{[1.05,1.57]}$ [$\mathbf{1.35}$] & $\mathbf{[0.209,0.282]}$ [$\mathbf{0.264}$] & $\mathbf{0.0}$ & $\mathbf{0.0}$ \\
\noalign{\smallskip}\hline\noalign{\smallskip}
\multicolumn{8}{c}{Reference benchmarks from Malik \emph{et al.} (2026)~\cite{Malik2026quark} and Ecker \emph{et al.} (2025)~\cite{Ecker2025}} \\
\noalign{\smallskip}\hline\noalign{\smallskip}
Nucleonic & $65{,}162$ & -- & Peak $\approx -0.55$ ($<-0.2$) & Peak $<1.3$ [$1.26$] & $0.26$--$0.30$ [$0.281$] & Low & $\approx 0$ \\
Hyperonic & $125{,}773$ & -- & Neg.\ tail ($<-0.2$) & Narrow [$1.52$] & $0.24$--$0.27$ [$0.255$] & Low & $\approx 0$ \\
Hybrid & $24{,}396$ & -- & Shifted high [$-0.240$] & Broad [$1.69$] & $0.24$--$0.29^{a}$ & $\simeq 41$ & High \\
Golden B--F & $5/6$ & -- & $[-0.162,+0.014]$ & $[1.69,1.97]$ & -- & $100$ & $80$--$100$ \\
\noalign{\smallskip}\hline
\end{tabular}
\end{table*}

\subsection{Physical origin of the negative shift in $X$}
\label{subsec:mechanism}

\begin{figure}[t]
    \centering
    \includegraphics[width=\columnwidth]{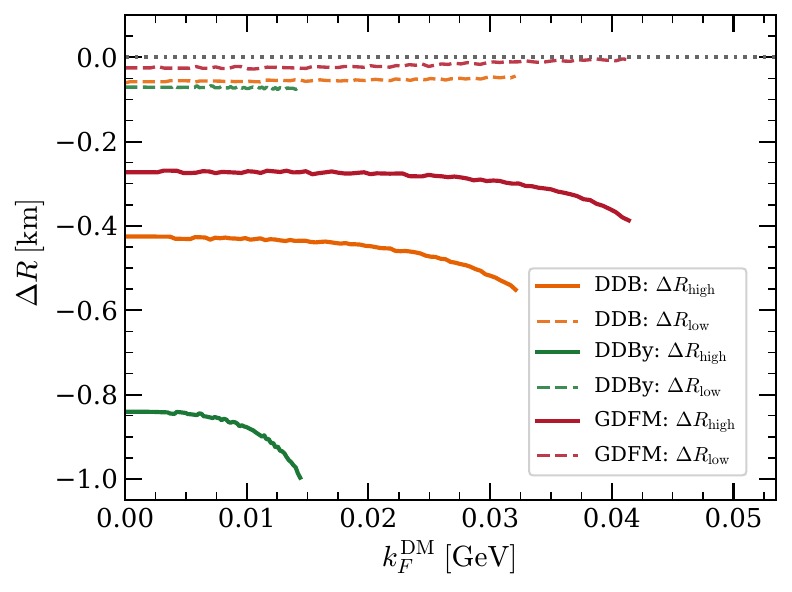}
    \caption{Decomposition of the radius contrast $X = \dRhigh - \dRlow$ into the upper-mass radius contraction $\dRhigh = R(2.0) - R(1.6)$ (solid curves) and the intermediate-mass radius change $\dRlow = R(1.6) - R(1.4)$ (dashed curves) versus $\kFDM$ for DDB, DDBy, and GDFM. While $\dRlow$ remains close to zero throughout the $2.0\,\Msun$-viable domain, $\dRhigh$ plunges steeply downward as DM lowers $\Mmax \to 2.0\,\Msun$, driving $X$ strictly more negative.}
    \label{fig:mech}
\end{figure}

Why does deconfined quark matter push $X$ \emph{upward} (toward $X > -0.2\;\mathrm{km}$), whereas Higgs-portal fermionic DM pushes $X$ \emph{downward} (more negative)? The physical mechanism is cleanly exposed by decomposing $X = \dRhigh - \dRlow$ into its upper-mass interval $\dRhigh = R(2.0) - R(1.6)$ and lower-mass interval $\dRlow = R(1.6) - R(1.4)$, plotted against $\kFDM$ in Fig.~\ref{fig:mech} and tabulated in Table~\ref{tab:benchmarks}.

In all three DM-admixed models, the $1.4\,\Msun$ and $1.6\,\Msun$ stars straddle or lie immediately above the maximum-radius turning point $\Mturn \simeq 1.25$--$1.50\,\Msun$, where the $M$--$R$ curve is nearly vertical ($dR/dM \approx 0$). Consequently, $\dRlow = R(1.6) - R(1.4)$ stays tiny and nearly invariant across the entire $2.0\,\Msun$-viable DM range. In GDFM, $|\dRlow|$ actually shrinks from $0.025\;\mathrm{km}$ to $0.007\;\mathrm{km}$ as $\Mturn$ drifts upward toward $1.5\,\Msun$. In DDB, $\dRlow$ remains tightly bracketed within $[-0.058, -0.048]\;\mathrm{km}$ and in DDBy, $\dRlow$ varies only from $-0.071$ to $-0.075\;\mathrm{km}$.

By contrast, $\dRhigh = R(2.0) - R(1.6)$ is directly governed by the proximity of the $2.0\,\Msun$ configuration to the gravitational-stability turnover at $\Mmax(\kFDM)$, where $dR/dM \to -\infty$. Because captured fermionic DM softens the EoS globally without introducing a stiff high-density quark phase that re-stiffens the upper branch, increasing $\kFDM$ continuously pulls $\Mmax$ downward toward $2.0\,\Msun$. As $\Mmax(\kFDM) - 2.0\,\Msun$ closes toward zero, the $2.0\,\Msun$ star accelerates onto the sharply bending crown of the $M$--$R$ curve. This causes $\dRhigh$ to plunge steeply: from $-0.425$ to $-0.557\;\mathrm{km}$ in DDB, from $-0.840$ to $-1.000\;\mathrm{km}$ in DDBy, and from $-0.273$ to $-0.397\;\mathrm{km}$ in GDFM. Because $X = \dRhigh - \dRlow$ subtracts an almost constant near-zero $\dRlow$ from a rapidly plunging negative $\dRhigh$, $X$ necessarily becomes more negative as DM accumulates.

This contrasts sharply with the hybrid quark-star mechanism in Ref.~\cite{Malik2026quark}. Hybrid stars that satisfy $X > -0.2\;\mathrm{km}$ either possess a stiff hadronic branch below $1.6$--$1.8\,\Msun$ (producing a \emph{positive} or weakly negative $\dRlow$ and a high turning point $\Mturn > 1.7\,\Msun$) or undergo an early/moderate deconfinement transition into a sufficiently stiff quark core (such as MFTQCD or NJL with vector repulsion) that keeps $R(2.0) - R(1.6)$ modest relative to $R(1.6) - R(1.4)$. Softening by purely gravitational loading from heavy, nearly pressureless fermionic DM produces the exact opposite curvature signature---resembling hyperonic softening in its downward push on $X$, and moving strictly away from the hybrid-star domain.

\subsection{Turning-point mass $\Mturn$ and the joint $(X, \Mturn)$ diagnostic plane}
\label{subsec:Mturn}

\begin{figure*}[t]
    \centering
    \includegraphics[width=\textwidth]{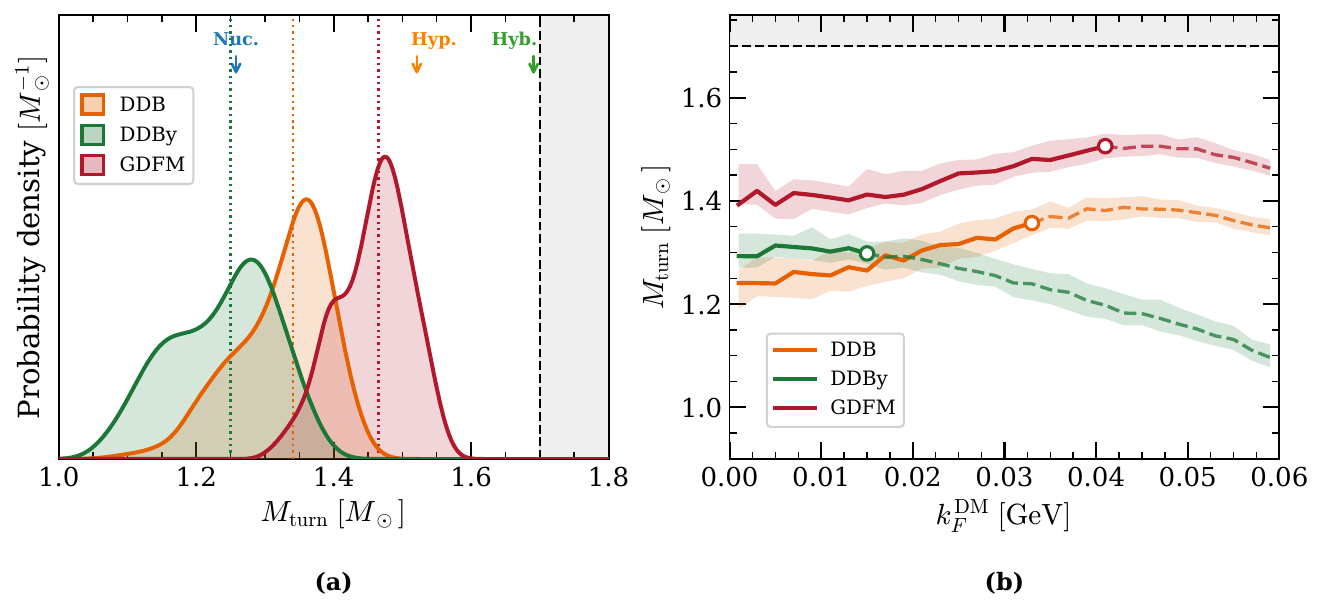}
    \caption{(a) Normalized distributions of the radius-maximum turning-point mass $\Mturn$ ($dR/dM = 0$ above $1.0\,\Msun$) across all $5{,}000$ DM-admixed EoSs per model. Dotted vertical lines indicate medians ($1.340$, $1.250$, and $1.465\,\Msun$ for DDB, DDBy, and GDFM). Colored top arrows mark the class medians from Ref.~\cite{Malik2026quark} for nucleonic ($1.258\,\Msun$), hyperonic ($1.521\,\Msun$), and hybrid ($1.691\,\Msun$) stars, and the dashed vertical black line denotes the hybrid criterion $\Mturn = 1.7\,\Msun$ of Ref.~\cite{Malik2026quark}. (b) $\Mturn$ (with $25\text{th}$--$75\text{th}$ percentile bands) versus $\kFDM$. Solid segments indicate $\Mmax \ge 2.0\,\Msun$, open circles mark $\kFmax$, and dashed continuations trace configurations with $\Mmax < 2.0\,\Msun$. The dashed horizontal black line denotes the hybrid criterion $\Mturn = 1.7\,\Msun$ of Ref.~\cite{Malik2026quark}.}
    \label{fig:Mturn}
\end{figure*}

We next examine the first criterion of Malik \emph{et al.}~\cite{Malik2026quark}: the stellar mass at the maximum-radius configuration $\Mturn$ ($dR/dM = 0$ above $1.0\,\Msun$). Figure~\ref{fig:Mturn}(a) shows the distributions of $\Mturn$ across all $15{,}000$ DM-admixed EoSs, while Fig.~\ref{fig:Mturn}(b) tracks the binned median and interquartile spread of $\Mturn$ as a function of $\kFDM$ across the entire $[0, 0.06]\;\mathrm{GeV}$ scan.

Across the full catalog, $\Mturn$ spans $[1.062, 1.461]\,\Msun$ (median $1.340\,\Msun$) for DDB, $[1.046, 1.399]\,\Msun$ (median $1.250\,\Msun$) for DDBy, and $[1.308, 1.570]\,\Msun$ (median $1.465\,\Msun$) for GDFM (pooled median $1.345\,\Msun$, or $1.358\,\Msun$ when restricted to $\Mmax \ge 2.0\,\Msun$). Not a single configuration among all $15{,}000$ DM-admixed EoSs reaches $\Mturn > 1.7\,\Msun$ (the grey shaded region). The global maximum observed anywhere in our catalog is $1.570\,\Msun$ (for GDFM near $\kFDM \approx 0.04\;\mathrm{GeV}$), leaving a clean $\ge 0.13\,\Msun$ margin below the $1.7\,\Msun$ quark-matter threshold.

Figure~\ref{fig:Mturn}(b) reveals a nuanced, functional-dependent evolution of $\Mturn(\kFDM)$ that reflects the interplay between crust/outer-core compactification and maximum-mass suppression. In the stiffer DDB and GDFM models, adding DM initially shifts $\Mturn$ \emph{mildly upward}---from $\sim 1.24\,\Msun$ to $\sim 1.39\,\Msun$ in DDB and from $\sim 1.40\,\Msun$ to $\sim 1.51\,\Msun$ in GDFM as $\kFDM$ increases from $0$ to $\sim 0.042\;\mathrm{GeV}$---before gently declining at extreme DM content ($\kFDM > 0.045\;\mathrm{GeV}$). This modest upward drift plausibly arises because the uniform DM energy density disproportionately compresses low-mass ($M \lesssim 1.2\,\Msun$) stars, tilting the lower $M(R)$ branch toward slightly positive $dR/dM$ and pushing the radius maximum into the $1.35$--$1.50\,\Msun$ window (overlapping the lower half of the hyperonic turning-point distribution of Ref.~\cite{Malik2026quark}, whose median lies at $1.521\,\Msun$). Conversely, in the softer DDBy functional $\left(\Mmax(k_F^{DM}=0\, GeV) = 2.015\,\Msun \right)$, DM drives $\Mmax$ down so rapidly that the entire $M$--$R$ turnover recedes monotonically toward lower masses, reducing $\Mturn$ smoothly from $\sim 1.31\,\Msun$ at $\kFDM = 0$ down to $\sim 1.08\,\Msun$ at $\kFDM = 0.06\;\mathrm{GeV}$.

\begin{figure*}[t]
    \centering
    \includegraphics[width=0.95\textwidth]{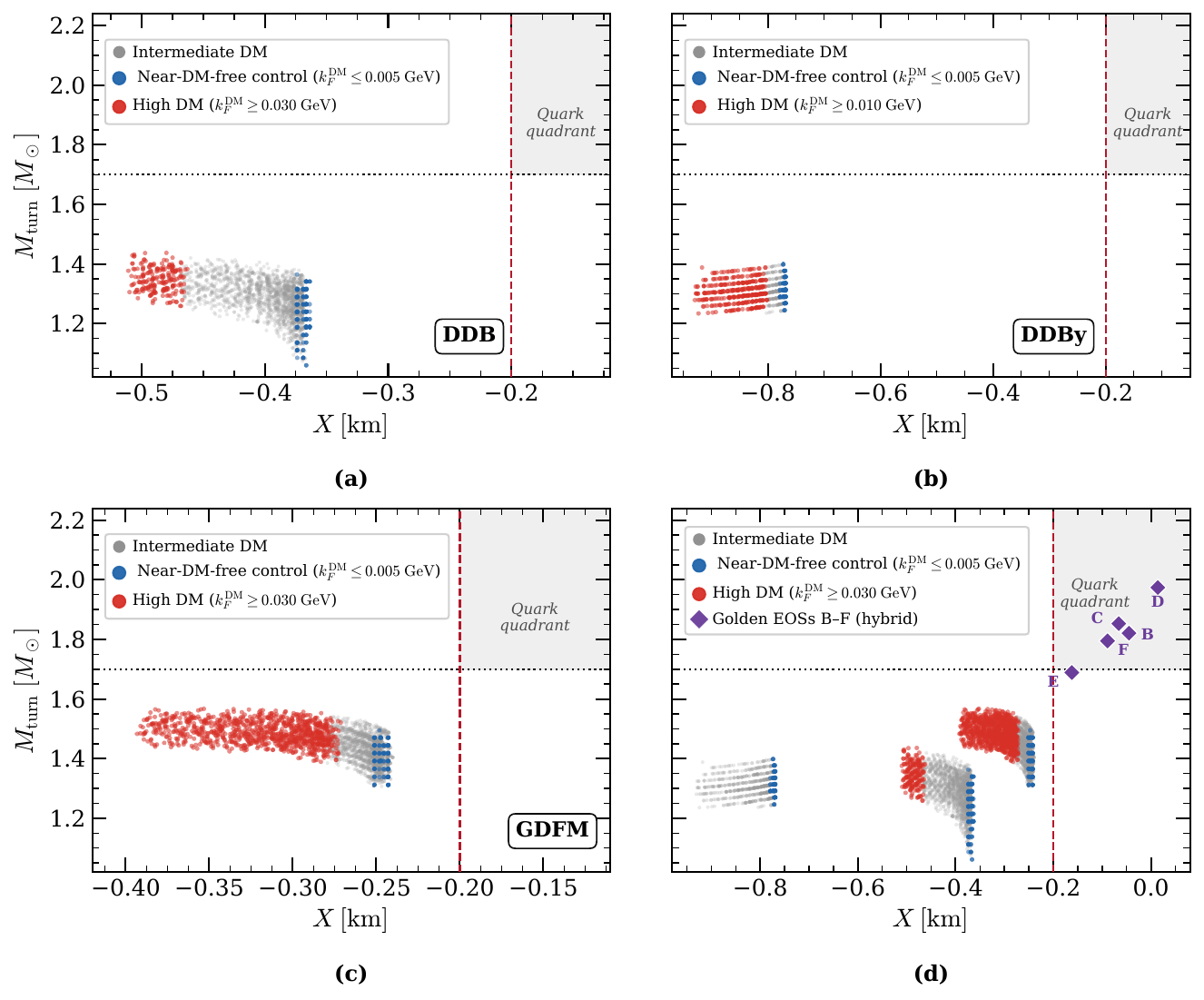}
    \caption{Joint $(X, \Mturn)$ diagnostic plane for $2.0\,\Msun$-eligible DM-admixed NSs: (a) DDB, (b) DDBy, (c) GDFM, and (d) pooled ensemble compared against the five nonparametric ``golden'' EoSs B--F of Ecker \emph{et al.}~\cite{Ecker2025} with resolved turning points (purple diamonds, Table~S1 of Ref.~\cite{Malik2026quark}). Points are colored by DM regime: near-DM-free control ($\kFDM \le 0.005\;\mathrm{GeV}$, blue), intermediate $\kFDM$ (grey), and high-DM ($\kFDM \ge 0.030\;\mathrm{GeV}$ in panels a, c, d; $\kFDM \ge 0.010\;\mathrm{GeV}$ in panel b, red). Vertical red dashed ($X = -0.2\;\mathrm{km}$) and horizontal black dotted ($\Mturn = 1.7\,\Msun$) lines delimit the upper-right quark-matter quadrant (shaded grey), which remains completely empty across all DM-admixed ensembles.}
    \label{fig:Mturn_vs_X}
\end{figure*}

Combining both diagnostics in the two-dimensional $(X, \Mturn)$ plane (Fig.~\ref{fig:Mturn_vs_X}) provides an unambiguous geometric verdict. The vertical threshold $X = -0.2\;\mathrm{km}$ and horizontal threshold $\Mturn = 1.7\,\Msun$ partition the plane into four quadrants, with the upper-right quadrant defining the high-confidence quark-matter domain identified by Malik \emph{et al.}~\cite{Malik2026quark}. In all three models---panels (a)--(c)---increasing $\kFDM$ moves stars from the blue control column ($\kFDM \le 0.005\;\mathrm{GeV}$) \emph{horizontally leftward} into the red high-DM cluster at more negative $X$, while $\Mturn$ remains strictly below $1.57\,\Msun$. In the pooled view of Fig.~\ref{fig:Mturn_vs_X}(d), the separation between DM-admixed stars (confined exclusively to the lower-left quadrant, $X \le -0.240\;\mathrm{km}$ and $\Mturn \le 1.570\,\Msun$) and the five golden hybrid-favored EoSs B--F (clustering tightly in and around the upper-right quark-matter quadrant, $X \in [-0.162, 0.014]\;\mathrm{km}$ and $\Mturn \in [1.689, 1.974]\,\Msun$) is complete. Hence, even in the simultaneous presence of substantial Higgs-portal fermionic DM, a future observational determination of $X > -0.2\;\mathrm{km}$ and $\Mturn > 1.7\,\Msun$ remains a clean, uncontaminated phenomenological signature of deconfined quark matter.

\subsection{Compactness diagnostics ($\Cmax$ and $C_{1.4}$) and breaking the DM--hyperon degeneracy}
\label{subsec:compactness}

\begin{figure*}[t]
    \centering
    \includegraphics[width=\textwidth]{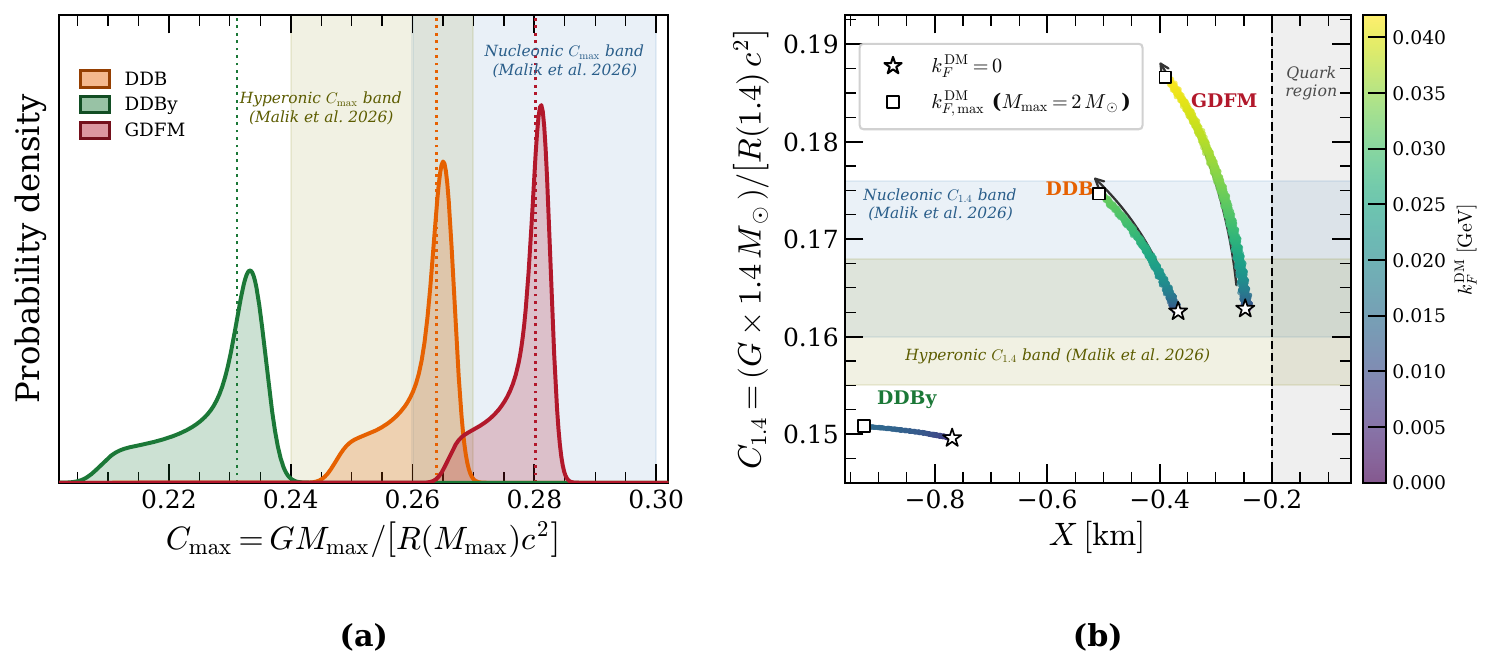}
    \caption{(a) Distributions of the maximum-mass compactness $\Cmax=\frac{GM_{max}}{R(M_{max})c^2}$ for DDB, DDBy, and GDFM across all $5{,}000$ DM-admixed EoSs per model, overlaid with the nucleonic ($0.26$--$0.30$, light blue) and hyperonic ($0.24$--$0.27$, olive) bands reported in Fig.~5 of Ref.~\cite{Malik2026quark}. (b) Evolutionary trajectories of $2.0\,\Msun$-eligible DM-admixed models in the $(X, C_{1.4}=\frac{G\times1.4M_{\odot}}{R(1.4)c^2})$ plane, colored by $\kFDM$. Stars mark $\kFDM = 0$ and open squares mark $\kFmax$ ($\Mmax = 2.0\,\Msun$), with arrows indicating increasing DM content. The horizontal light-blue and olive bands denote the typical nucleonic and hyperonic $1.4\,\Msun$ compactness domain ($C_{1.4} \approx 0.155$--$0.168$ for hyperonic and $C_{1.4} \approx 0.160$--$0.176$ for nucleonic) from Fig.~S1 of Ref.~\cite{Malik2026quark}. Unlike hyperons, Higgs-portal DM drives stars upward in $C_{1.4}$ while shifting $X$ leftward.}
    \label{fig:compactness}
\end{figure*}

While Higgs-portal DM is cleanly separated from hybrid quark stars in the $(X, \Mturn)$ plane, a subtler degeneracy exists between DM-admixed stars and \emph{hyperonic} stars: both softening mechanisms shift $X$ toward negative values ($X < -0.2\;\mathrm{km}$), keep $\Mturn \lesssim 1.57\,\Msun$, and reduce $\Mmax$ and $\Cmax=\frac{GM_{max}}{R(M_{max})c^2}$. To investigate whether this DM--hyperon degeneracy can be lifted using mass--radius observables alone, Fig.~\ref{fig:compactness} examines both the maximum-mass compactness $\Cmax$ and the canonical $1.4\,\Msun$ compactness $C_{1.4}=\frac{G\times1.4M_{\odot}}{R(1.4)c^2}$.

Figure~\ref{fig:compactness}(a) displays the probability densities of $\Cmax$ across all $15{,}000$ EoSs alongside the pooled nucleonic ($0.26$--$0.30$, light-blue) and hyperonic ($0.24$--$0.27$, olive) compactness bands of Malik \emph{et al.}~\cite{Malik2026quark}. In every model, increasing $\kFDM$ lowers $\Cmax$ systematically because the fractional reduction in $\Mmax$ outpaces the contraction of $R(\Mmax)$: DDB falls from $0.2656$ to $0.2466$ (median $0.2639$), GDFM falls from $0.2817$ to $0.2655$ (median $0.2802$), and DDBy falls from $0.2342$ to $0.2087$ (median $0.2312$). When restricted to $\Mmax \ge 2.0\,\Msun$, $\Cmax$ changes only mildly ($\Delta\Cmax \simeq -0.0004$ to $-0.0051$), keeping GDFM inside the nucleonic band ($0.277$--$0.282$), DDB right on the nucleonic--hyperonic overlap ($0.263$--$0.266$), and DDBy below the hyperonic floor ($0.234$). Thus, $\Cmax$ by itself mirrors the ambiguity already noted for hybrid stars in Ref.~\cite{Malik2026quark}. It cannot cleanly disentangle DM from hyperonic or soft nucleonic EoSs.

However, a powerful physical distinction emerges at the \emph{canonical} mass $1.4\,\Msun$, as illustrated in the $(X, C_{1.4})$ plane of Fig.~\ref{fig:compactness}(b). As demonstrated in the Supplemental Material (Fig.~S1) of Malik \emph{et al.}~\cite{Malik2026quark}, hyperonic EoSs that satisfy the $2.0\,\Msun$ constraint exhibit \emph{smaller} $C_{1.4}$ (larger $R_{1.4}$) than purely nucleonic stars---typically occupying $C_{1.4} \approx 0.155$--$0.168$ across DDB, DDBy, DDMEX, DDMEXy, and RMFNL. The physical reason is straightforward: hyperons appear only above a threshold baryon density ($\rho \gtrsim 2\rho_0$), so $1.4\,\Msun$ hyperonic stars contain negligible hyperon fractions. To survive $2.0\,\Msun$ despite subsequent high-density hyperon softening, the underlying nucleonic sector must be intrinsically stiffer at $1$--$2\rho_0$, inflating $R_{1.4}$ and lowering $C_{1.4}$.

Higgs-portal fermionic DM operates in the \emph{exact opposite direction} at $1.4\,\Msun$. Because the trapped DM energy density acts across the entire stellar core without a high-density onset threshold, increasing $\kFDM$ contracts $R_{1.4}$ steeply and pushes $C_{1.4}$ \emph{upward} while simultaneously driving $X$ leftward:
{\renewcommand{\labelenumi}{(\roman{enumi})}%
\begin{enumerate}
    \item In \textbf{DDB}, $C_{1.4}$ rises from $0.1626$ ($\kFDM = 0$) to $0.1747$ at $\kFmax = 0.0325\;\mathrm{GeV}$ (and reaches $0.2237$ at $\kFDM = 0.06\;\mathrm{GeV}$).
    \item In \textbf{GDFM}, $C_{1.4}$ climbs steeply from $0.1629$ to $0.1866$ at $\kFmax = 0.0419\;\mathrm{GeV}$---well above the entire nucleonic and hyperonic $1.4\,\Msun$ compactness bands of Ref.~\cite{Malik2026quark} (which terminate near $C_{1.4} \approx 0.176$).
    \item In \textbf{DDBy}, $C_{1.4}$ starts low ($0.1496$) due to its large baseline radius and rises slightly to $0.1508$ before $2.0\,\Msun$ censoring intervenes at $\kFmax = 0.0146\;\mathrm{GeV}$.
\end{enumerate}}

Note that for DDB and DDBy the shift in $C_{1.4}$ stays inside (or below) the nucleonic/hyperonic bands up to $\kFmax$, so the separation from hyperonic stars is clean only for sufficiently large DM content ($C_{1.4} \gtrsim 0.18$, as reached by GDFM) or when the baryonic baseline is independently known. This reveals a coherent four-way compositional map across measurable $M$--$R$ quantities:
\begin{enumerate}
    \item \emph{Hybrid (quark) stars}: $X > -0.2\;\mathrm{km}$ and/or $\Mturn > 1.7\,\Msun$.
    \item \emph{Purely nucleonic stars}: $X < -0.2\;\mathrm{km}$, $\Mturn \lesssim 1.35\,\Msun$ (or no turning point), $\Cmax \in [0.26, 0.30]$, $C_{1.4} \sim 0.160$--$0.176$.
    \item \emph{Hyperonic stars}: strongly negative $X < -0.2\;\mathrm{km}$, narrow $\Mturn \sim 1.5\,\Msun$, reduced $\Cmax \in [0.24, 0.27]$, and \emph{reduced} canonical compactness $C_{1.4} \sim 0.155$--$0.168$ (larger $R_{1.4}$).
    \item \emph{Higgs-portal DM-admixed stars}: strongly negative $X \in [-0.93, -0.24]\;\mathrm{km}$ ($\Delta X \simeq -0.15\;\mathrm{km}$), $\Mturn \lesssim 1.57\,\Msun$, reduced $\Cmax$, and \emph{elevated} canonical compactness $C_{1.4}$ (reaching $0.175$--$0.187$ while maintaining $\Mmax \ge 2.0\,\Msun$, accompanied by a pronounced collapse of $\Lambda_{1.4}$~\cite{Molla2026imprints}).
\end{enumerate}
In particular, observing a compact $1.4\,\Msun$ NS ($R_{1.4} \lesssim 11.5\;\mathrm{km}$, i.e., $C_{1.4} \gtrsim 0.18$, reminiscent of the recent NICER measurement of PSR~J0614$-$3329~\cite{Mauviard2025}) together with a massive $2.0\,\Msun$ pulsar yielding $X \lesssim -0.3\;\mathrm{km}$ and $\Mturn \lesssim 1.55\,\Msun$ would strongly disfavor both hyperonic and quark-core interpretations while matching the trajectory of a DM-admixed stiff nuclear functional such as GDFM (for DDB, $R_{1.4}$ remains above $11.8\;\mathrm{km}$ at $\kFmax$).

We note that $X$ alone does not identify DM unless the baryonic EoS is known. It should be combined with additional observables such as $C_{1.4}$ ($R_{1.4}$) and $\Lambda_{1.4}$~\cite{Molla2026imprints}. Several theoretical caveats further delimit the scope of the present study and point toward natural extensions. First, we adopted the single-fluid Higgs-portal approximation with a spatially uniform $\kFDM$ across the stellar core, following Refs.~\cite{Panotopoulos2017,Das2019,Molla2026imprints}. In two-fluid general-relativistic frameworks where DM interacts only gravitationally with baryons~\cite{Tolos2015,Dengler2022,Barbat2024,Giangrandi2023,Rutherford2023}, a dark \emph{core} reproduces the same compactification and $\Mmax$ softening seen here. By contrast, a dark \emph{halo} extending beyond the baryonic surface can enlarge the gravitational radius and potentially alter $X$ in a qualitatively different way. Extending the $X$ and $\Mturn$ analysis to two-fluid bosonic and self-interacting fermionic DM models is therefore an important next step. Second, we fixed $m_\chi = 200\;\mathrm{GeV}$ and $y_{\mathrm{DM}} = 0.01$ and examined three representative DDRMF parameter sets rather than sampling full Bayesian baryonic posteriors conditioned on $\chi$EFT, pQCD, and astrophysical data~\cite{Cartaxo2026}. Folding $\kFDM$ (and $m_\chi$) directly into a joint Bayesian DDRMF inference---and confronting the resulting posterior against non-radial $f$-mode asteroseismology~\cite{Shirke2024} as well as hyperonic and $\Delta$-isobar extensions~\cite{Huang2025hyperons,Li2019delta}---will further sharpen the multi-observable separation of DM from hadronic exotica.

\section{Conclusions}
\label{sec:conclusions}

Motivated by the mass--radius curvature criteria recently proposed by Malik \emph{et al.}~\cite{Malik2026quark} to identify quark matter in NS cores ($X > -0.2\;\mathrm{km}$ and $\Mturn > 1.7\,\Msun$), we have systematically investigated what values and ranges of $X$, $\Mturn$, and $\Cmax$ arise when NSs harbor Higgs-portal fermionic DM. Using three DDRMF models---DDB, DDBy, and GDFM---coupled to a $200\;\mathrm{GeV}$ neutralino DM fermion via Standard-Model Higgs exchange, we constructed $15{,}000$ DM-admixed EoSs spanning $\kFDM \in [0, 0.06]\;\mathrm{GeV}$ ($5{,}000$ per model) and evaluated their hydrostatic structure and geometric diagnostics. Our principal conclusions are:

\begin{enumerate}
    \item \textbf{Allowed ranges of $X$ for DM-admixed NSs}: Requiring $\Mmax \ge 2.0\,\Msun$ imposes model-dependent DM upper bounds of $\kFmax = 0.0325\;\mathrm{GeV}$ (DDB, $54.2\%$ eligible), $0.0146\;\mathrm{GeV}$ (DDBy, $24.3\%$ eligible), and $0.0419\;\mathrm{GeV}$ (GDFM, $69.9\%$ eligible), leaving $7{,}418$ eligible EoSs. Across these sequences, $X$ occupies $[-0.511, -0.364]\;\mathrm{km}$ (median $-0.383\;\mathrm{km}$) for DDB, $[-0.931, -0.769]\;\mathrm{km}$ (median $-0.782\;\mathrm{km}$) for DDBy, and $[-0.393, -0.240]\;\mathrm{km}$ (median $-0.256\;\mathrm{km}$) for GDFM, spanning $X \in [-0.931, -0.240]\;\mathrm{km}$ overall (pooled median $-0.368\;\mathrm{km}$).

    \item \textbf{Robustness of quark-matter diagnostics against DM contamination}: Increasing $\kFDM$ monotonically drives $X$ \emph{more negative} (strictly away from $-0.2\;\mathrm{km}$) because DM lowers $\Mmax$ toward $2.0\,\Msun$, causing the upper-mass radius contraction $\dRhigh = R(2.0) - R(1.6)$ to plunge while $\dRlow = R(1.6) - R(1.4)$ stays nearly constant near zero. Simultaneously, $\Mturn$ remains confined to $1.05$--$1.57\,\Msun$ across all $15{,}000$ configurations. Consequently, $0/7{,}418$ ($0\%$) satisfy $X > -0.2\;\mathrm{km}$ and $0/15{,}000$ ($0\%$) satisfy $\Mturn > 1.7\,\Msun$. The upper-right quark-matter quadrant of the $(X, \Mturn)$ plane---populated by five of the six agnostic golden EoSs of Ecker \emph{et al.}~\cite{Ecker2025}---cannot be mimicked by Higgs-portal fermionic DM within the explored model space.

    \item \textbf{Near-universal DM scaling of $\Delta X$}: Despite differing by a factor of about three in baseline $X(0)$ and $\kFmax$, all three nuclear functionals exhibit virtually identical total shifts $\Delta X_{\max} \simeq -0.144$ to $-0.161\;\mathrm{km}$ up to the $2.0\,\Msun$ limit and collapse onto the near-universal power law $\Delta X(u) = -0.139\,u^{3.87}\;\mathrm{km}$ ($u = \kFDM/\kFmax$, $\mathrm{RMSE} = 0.0056\;\mathrm{km}$).

    \item \textbf{DM--hyperon degeneracy breaking via $C_{1.4}$}: Combining $X$ with the canonical compactness $C_{1.4}$ helps to break the qualitative degeneracy between DM-admixed and hyperonic stars.  Hyperon onset requires stiffer low-density matter and yields smaller $C_{1.4}$ ($\sim 0.155$--$0.168$). By contrast, Higgs-portal DM compactifies $1.4\,\Msun$ stars, pushing $C_{1.4}$ upward (up to $0.175$--$0.187$ for $2.0\,\Msun$-viable stars) while driving $X$ negative.
\end{enumerate}

Together with our companion analysis of tidal deformability and the mass--radius slope~\cite{Molla2026imprints}, these findings reinforce a multi-observable strategy for dense-matter spectroscopy. The pair $(X,\Mturn)$ provides a DM-immune filter for quark deconfinement. Meanwhile, combining $X$ with canonical compactness $C_{1.4}$ and tidal deformability $\Lambda_{1.4}$ offers a promising pathway to isolate DM softening from hyperonic and nucleonic uncertainties in the era of next-generation X-ray and gravitational-wave observatories.

\section*{Acknowledgements}
M.~Molla and S.~Akhtar thank the Inter-University Centre for Astronomy and Astrophysics (IUCAA), Pune, India, for providing research facilities. M.~Molla also acknowledges the University Grants Commission (UGC) for financial support through a Senior Research Fellowship (SRF). S.~Akhtar acknowledges the Department of Science and Technology (DST), Government of India, for financial support through an INSPIRE Fellowship. M.~Kalam thanks ICARD, Aliah University, for research facilities and IUCAA for the Associateship Programme. The authors gratefully acknowledge fruitful discussions with Tuhin Malik, researcher in physics at the University of Coimbra (CFisUC), Coimbra, Portugal.

\section*{Data Availability Statement}
All equation-of-state catalogs, mass--radius sequences, and derived diagnostic summary tables analyzed in this manuscript were generated numerically via the coupled DDRMF--Higgs-portal modeling pipeline described in Sec.~\ref{sec:methodology} and are available from the corresponding author upon reasonable request.

\section*{Conflict of Interest}
The authors declare that they have no known competing financial interests or personal relationships that could have appeared to influence the work reported in this paper.

\bibliographystyle{spphys}
\bibliography{references}

\end{document}